%% file: paper.tex
\documentclass[11pt]{article}
\usepackage{amsmath,amssymb}
\usepackage{graphicx}
\usepackage{url}
\usepackage{subcaption}
\usepackage{booktabs}
\usepackage{array,longtable}
\usepackage{threeparttable}
\usepackage{eso-pic}
\usepackage{placeins}
\usepackage{pdflscape}
\usepackage[round,authoryear]{natbib}
\usepackage[normalem]{ulem}
\usepackage[hidelinks]{hyperref}
\renewcommand{\thetable}{\Roman{table}}
\newcommand{\LandscapePageNumber}{%
  \AddToShipoutPictureFG*{%
    \AtPageUpperLeft{%
      \put(\LenToUnit{\dimexpr\paperwidth-1.1cm\relax},\LenToUnit{-0.5\paperheight}){%
        \makebox(0,0){\rotatebox{90}{\thepage}}%
      }%
    }%
  }%
}
\title{Minimum Wage in Production Networks}
\author{Karahan Keskiner}
\date{}
\hypersetup{
  pdftitle={Minimum Wage in Production Networks},
  pdfauthor={Karahan Keskiner}
}

\begin{document}

\hypersetup{pageanchor=false}
\begin{titlepage}
\thispagestyle{empty}
\enlargethispage{0.45in}
\begingroup
\fontfamily{ptm}\selectfont

\centering
\vspace*{-0.2in}

\noindent\makebox[\textwidth][c]{%
  \begin{minipage}{0.84\paperwidth}
  \centering
  {\fontsize{22}{27}\selectfont\bfseries
  Minimum Wage in Production Networks\par}
  \end{minipage}%
}

\vspace{0.45in}

{\fontsize{14}{17}\selectfont
Karahan Keskiner\textsuperscript{*}\par}

\vspace{0.24in}

{\fontsize{13}{16}\selectfont
First draft: June 30, 2026. This version: December 10, 2026.\par}

\vspace{0.42in}

{\fontsize{11.5}{14}\selectfont\bfseries Abstract\par}

\vspace{0.16in}

\noindent\makebox[\textwidth][c]{%
  \begin{minipage}{0.68\paperwidth}
  \fontsize{10.5}{14.5}\selectfont
  \setlength{\parindent}{0pt}
  \setlength{\parskip}{0pt}
How does a minimum-wage increase affect a firm and its workers when it raises wages at that firm, at its suppliers, or at its buyers? We study the 2016 minimum-wage increase in Turkey using linked administrative data on workers, firm balance sheets, and firm-to-firm transactions. Low-wage firms directly exposed to the reform raise wages but show weaker growth in employment, sales, materials purchases and face a higher probability of exit. Firms with low-wage suppliers or buyers also face weaker growth in employment, sales, and materials purchases and are more likely to exit. These patterns are consistent with higher input costs from suppliers and weaker demand from buyers as exposed trading partners face higher wage costs. Among surviving firms, those with more exposed suppliers shift purchases toward higher-wage suppliers, and those with more exposed buyers shift sales toward higher-wage buyers. Worker-level results show that wage gains are largest for workers who earned below or near the new minimum wage before the reform. Workers whose initial employers are more exposed, directly or through their trading partners, see slower growth in days worked and are more likely to leave formal employment. Among workers still in formal employment two years later, those from initially low-wage firms shift toward higher-wage employers, while those exposed through low-wage suppliers or buyers shift toward firms with higher-wage suppliers or buyers, respectively.

  \end{minipage}%
}

\vspace{0.42in}

\noindent\makebox[\textwidth][c]{%
  \begin{minipage}{0.76\paperwidth}
  \fontsize{11}{14}\selectfont
  \par

  \vspace{0.22in}

  \par
  \end{minipage}%
}

\vfill

\noindent\makebox[\textwidth][c]{%
  \begin{minipage}{0.76\paperwidth}
  \raggedright
  \rule{0.32\paperwidth}{0.4pt}\par
  \vspace{0.05in}
  {\fontsize{9}{12}\selectfont
  \textsuperscript{*}Pennsylvania State University (kak6660@psu.edu). We are grateful to Paul Grieco, Kala Krishna, Bradley Setzler, James Tybout, Ewout Verriest, Kai-Jie Wu, and Stephen Yeaple for valuable comments and suggestions. Financial support from the Ed Green Graduate Fund and the College of the Liberal Arts, both at Penn State, is gratefully acknowledged. We used OpenAI's ChatGPT to improve the clarity of the manuscript and to review and revise code. Anthropic's Claude and Refine.ink were used to check the paper for consistency. We reviewed and edited all output and take full responsibility for the paper's content. We thank the Ministry of Industry and Technology of the Republic of Turkey for granting access to the Enterprise Information System (EIS) and supporting its use on Ministry premises. The views expressed in this paper are those of the authors and should not be taken as representing those of the Ministry or any other agency of the Government of Turkey.\par}
  \end{minipage}%
}

\endgroup
\end{titlepage}

\hypersetup{pageanchor=true}
\pagenumbering{arabic}

\section{Introduction}

The minimum wage is the most studied policy in labor economics and one of the most widely debated. While new theory, data, and methods have challenged the predictions of neoclassical labor market models, the literature is still unsettled on the magnitude and direction of employment effects. One reason for this is that employment effects depend on the structure of product markets. Employment effects depend on whether firms can pass through cost increases to their consumers \citep{harasztosi2019,link2024price}, yet the literature has widely focused on labor markets in isolation. In addition to employment effects, policymakers who set minimum wages are typically concerned with product markets as well: minimum wages have been shown to increase prices \citep{aaronson2001price,aaronson2008minimum,clemens2026prices} and cause firm exit \citep{luca2018survival,mayneris2018improving}. Therefore, the effects of the minimum wage on labor and product markets matter by themselves and in tandem.

This paper examines how labor and product markets jointly shape the effects of minimum-wage policies, with a focus on production networks. To that end, we investigate the effects of a politically motivated minimum wage increase with significant bite in Turkey that was enacted in 2016, using a comprehensive firm-level panel data set that links detailed information on firms’ balance sheets, worker-level wage and employment records, and their trading partners. We use the micro-data on workers to construct measures of exposure for each firm prior to the new minimum wage. Moreover, using granular data on firm-to-firm trade, we construct similar measures for firms' trading partners and document how exposure from the product market through cost increases and reduced demand affects firms and their workers. We document four patterns in how firms and workers responded to the reform.

First, we use detailed firm-level data to examine how being subject to wage increases changes firms’ revenues, wages, and input composition. Using worker-level wage data, we calculate the percentage increase in each firm’s wage bill needed to meet the new wage floor. We call this measure \textbf{direct exposure}. Being directly exposed affects firms negatively: firms' wages and probabilities of exit go up, and their employment, sales, and expenditure on materials go down. We find an own-wage elasticity (OWE) of employment of -0.45, which is in line with the rest of the literature.\footnote{See \citet{dube2024minimum} for a survey of OWE findings by the minimum wage literature.} 

Second, information on firm-to-firm trade shows effects on otherwise unaffected firms when their trading partners are hit with wage shocks induced by the minimum wage: connecting the micro-data on wages to trading partners of a firm, we measure how firms are affected by having low wage suppliers and buyers. We define \textbf{upstream exposure} as the purchase-weighted average of a firm’s suppliers’ direct exposure. When suppliers face higher labor costs, the firms that buy from them may pay more for inputs. Firms with more exposed suppliers experience slower growth in days worked, materials spending, and sales. They are more likely to exit. We find the reduction in labor demand to be lower than in materials demand, with no effect on their wages. This is consistent with a model in which their suppliers pass through their wage increases by increasing prices, and a decreased relative price of labor. 

Similarly, a firm whose costs are not affected through its own wages (direct) or its suppliers' wages (upstream) can still be affected through \textbf{downstream exposure} through its buyers: If a firm's low-wage buyers shrink as their wages go up, their demand for the firm's good can rise or fall depending on whether low-wage labor and the product of the focal firm are gross substitutes or complements. Downstream exposure is the sales-weighted average of a firm's buyers' direct exposure. Firms with more exposed buyers experience slower growth in sales, days worked, and materials spending and are more likely to exit. These findings are consistent with a mechanism where firms face reduced demand from their buyers who experience cost increases. Hence, a firm's exposure in the goods market through its buyers and suppliers is crucial to account for even by researchers primarily interested in employment, since they affect employment through cost increases and reduced demand. We show omitting these two channels results in overestimating absolute OWE by 24\%.

Third, in addition to highlighting these channels through which minimum wages affect firms, we provide more direct evidence on reallocation in the goods market. We show all three types of exposure reduce the focal firm's share of its suppliers' sales and its buyers' purchases. Consistent with the finding that vulnerable firms lose sales, we find otherwise unaffected firms with low wage suppliers (high upstream exposure) tend to replace them with high wage suppliers without changes in their buyer profiles. Similarly, otherwise unaffected firms with low wage buyers (high downstream exposure) replace them with high wage buyers, but do not change their supplier profiles. Both customers and suppliers are reallocated to firms with initially higher wages and higher wage trading partners, giving less-exposed firms a larger role in the product market.

Fourth, we complement our firm-level findings with a worker-level analysis, using worker micro-data for two distinct purposes. We first examine the incidence of the policy across the pre-policy wage distribution by grouping workers into wage bins based on their baseline wages. We show that wage gains are largest for workers initially below or close to the new minimum wage, with smaller spillovers higher in the distribution, and that employment attachment weakens most clearly at the bottom. Then, we ask how workers are affected by the exposure of their baseline employers and their employers' baseline trading partners. Assigning workers the direct, upstream, and downstream exposure of their initial firm shows that workers exposed through their employer or their employer's location in the production network experience worse formal employment outcomes, including higher formal-sector exit and fewer days worked. We also follow workers who remain in formal employment in exposed firms over time. We show workers in low-wage firms at baseline switched to higher-wage firms, but not firms with high-wage buyers or suppliers. Workers who worked in firms with low supplier (buyer) wages switched to firms with higher-wage suppliers (buyers), but only modestly higher buyer (supplier) wages.

\textbf{Related work.} This paper relates to multiple strands of labor and network economics.
This study is among the few that employ administrative, firm-level data to examine the effects of minimum wages on firms and their margins of adjustment. \citet{dustmann2022reallocation} use micro-data on employment of German firms to investigate the effects of the introduction of a national minimum wage, finding heterogeneous employment responses and evidence for reallocation from low- to high-productivity firms. In parallel to \citet{luca2018survival} and \citet{mayneris2018improving}, they also provide evidence that being directly exposed increases exit probability. In the Turkish context, \citet{akgunduz2019impact} study how the 2016 minimum wage increase affected exporters, while \citet{bossavie_impact} find that the same increase led more firms to exit the formal sector, particularly small firms with low productivity.

We also contribute to the literature on non-labor market adjustments to the minimum wage. \citet{clemens2021firms} reviews evidence on several of these adjustments. \citet{aaronson2001price}, \citet{aaronson2008minimum} and \citet{clemens2026prices} show evidence of price increases induced by the minimum wage. \citet{harasztosi2019} document the same for Hungarian manufacturing firms. They also show input substitution and product market demand materially change labor market responses, building on the theoretical analysis in \citet{hamermesh1993labor}. \citet{ahlfeldt2022optimal} use a quantitative spatial general equilibrium model of Germany to study how minimum wages affect worker welfare through changes in employment, wages, and goods prices. We present results on both the labor and goods markets, and highlight how the two markets interact.

The main contribution of this paper, however, is that it provides a more rigorous investigation into how the labor and product markets are interconnected by using network data. An economy's production network determines how shocks are propagated to firms. \citet{demir2024financial} show that an unexpected import-tax increase in Turkey affected firms through their suppliers, while \citet{dhyne2025firm} show that Belgian exporters adjust purchases from domestic suppliers when foreign demand changes. We ask whether a minimum wage increase propagates in both directions when it raises labor costs at a firm's suppliers or buyers. \citet{demir2024oring} find that Turkish exporters facing stronger demand from richer countries hire workers with higher prior wages and form new trading relationships with domestic suppliers and buyers with higher pre-shock wages. Our paper complements these papers by providing empirical insight into how firms react to these shocks, using a major distortion on the labor market with significant bite.

Another major theme in the network literature is that upstream and downstream access can amplify or dampen between-firm heterogeneity.\linebreak
\citet{huneeus2021earnings} simulate differential responses to the minimum wage that depend on firms' networks and productivity. Specifically, their estimated model predicts that introducing a minimum wage reduces employment of lower-ability workers at smaller firms and increases it at larger and better-connected firms. \citet{berger2025minimum} also find that higher minimum wages shift employment toward larger firms in a model of strategic competition for workers calibrated to the US economy. Similarly, \citet{dustmann2022reallocation} find that the employment effects have opposite signs at large and small firms. We present results that are in the same vein as these papers, examining a rich set of firm outcomes and using a politically motivated policy as a natural experiment.

\section{Background and Data}

\subsection{Background}

Turkey has had a national minimum wage since 1974. The wage floor is set nationally, with no variation across regions, industries, or occupations. Normally, the minimum wage was revised every six-months through a tripartite process involving the government, worker representatives, and employer representatives. Historically, these increases closely tracked inflation.

\begin{figure}[htbp]
  \centering
  \includegraphics[width=\linewidth]{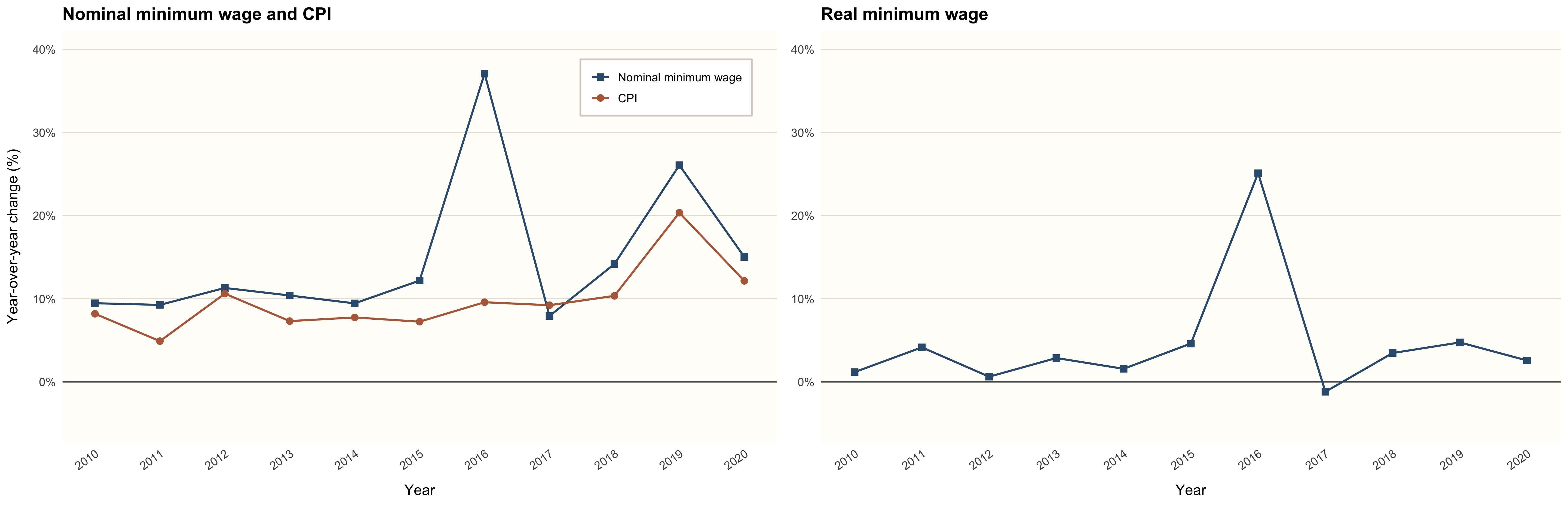}
  \caption{The left panel shows year-over-year changes in the nominal minimum wage and CPI. The right panel shows the corresponding year-over-year change in the real minimum wage.}
  \label{fig:turkeyMWAlt}
\end{figure}

The January 2016 reform was a sharp break from this pattern. The gross daily minimum wage rose from 42.45 TL in December 2015 to 54.90 TL in January 2016, an increase of 29.3\% in nominal terms.
\hyperref[fig:turkeyMWAlt]{Figure~\ref*{fig:turkeyMWAlt}} shows January-to-January changes in the nominal minimum wage, the consumer price index (CPI), and the real minimum wage.

The 2016 increase was large compared with earlier adjustments in Turkey and reached well into the wage distribution. Among 27 OECD countries with reported minimum and median wages, Turkey already had the highest minimum-wage-to-median-wage ratio before the reform in 2015 at 69.9\% and 74.9\% in 2016 after the reform \citep{oecddata}. As a result, the reform generated substantial cross-firm variation in exposure: firms with many low-wage workers faced a large wage-bill increase, while firms already paying higher wages were much less directly affected. This feature is central to the empirical strategy below, which uses pre-reform worker-level wages to measure each firm's exposure to the new wage floor.

There are two reasons to think that the motivation for this very sharp increase was political. First, it was a last-minute campaign promise by the incumbent Justice and Development Party before the national elections in November 2015. Second, Turkey already adjusted its minimum wage every 6 months, and previous increases had generally tracked inflation. The political motivation for this abrupt increase is the primary reason we consider this shock to be exogenous to the outcomes studied in this paper. Even after the November election, the timing and terms of the increase remained uncertain.\footnote{As late as December 12, employers surveyed by PERYÖN were still uncertain whether the increase would take effect in full in January or be phased in, and whether the promised net monthly wage of 1{,}300 TL included the minimum living allowance \citep[p.~2]{turkmenoglu2015asgari}.}

One concern in the Turkish setting is informality. If firms responded to the minimum wage by moving workers off the books, formal administrative records would not capture the full adjustment. Existing evidence, however, does not point to a broad increase in informality after the 2016 reform \citep{bossavie_impact}. The analysis should therefore be interpreted as measuring responses within the registered economy, while recognizing that informal employment is an important part of the Turkish institutional setting.

\subsection{Data}

We combine five administrative files from the Turkish Entrepreneur Information System (EIS), an administrative database maintained by the Ministry of Industry and Technology: the firm registry, annual firm accounts, VAT-based firm-to-firm transaction records, customs declarations, and employer-employee records. The files are linked through a common anonymized identifier, which corresponds to a tax-registered legal entity; this is the unit we refer to as a firm throughout the paper.

The firm registry and annual accounting files cover 2006--2022. The registry, drawn from Revenue Administration records, provides firms' industry, location, and establishment information. The accounting files, also drawn from Revenue Administration tax filings, report standard income-statement and balance-sheet items, including sales and input costs. All incorporated firms must file these accounts, while sole proprietorships and unlimited-liability firms file accounts when they exceed statutory size thresholds.\footnote{In 2016, these thresholds were approximately US\$56{,}000 in annual purchases or US\$77{,}000 in gross sales for firms selling goods, and approximately US\$30{,}000 in annual revenue for other firms \citep{akcigit2019facts}.} 

The firm-to-firm trade data are constructed from value-added tax (VAT) records and cover the period 2006--2021. They report the buyer, seller, year, and value of domestic transactions above the reporting threshold of 5{,}000 TL, approximately US\$1{,}800 in 2015. We aggregate these records to firm-pair-year observations and use them to measure each firm's domestic purchases and sales to other firms, and the characteristics of its buyers and suppliers. VAT liability is near-universal; the main exemption is financial services, whose transactions therefore do not appear in these records. Customs declarations, reported to the Ministry of Customs and Trade, cover 2006--2022 and provide import and export values and quantities by firm, product, and country.

Employers report quarterly to the Social Security Institution (SSI). The records cover registered private-sector employment from 2012 through 2022 and list each worker’s employer, daily wage, days worked, occupation, and demographic characteristics. We aggregate the quarterly records to the firm-year level to construct employment, total days worked, average daily wages, and the wage bill. Worker identifiers allow us to follow workers across firms and over time.

We use the consumer price index to express all monetary variables in 2015 Turkish lira. The linked records cover the registered private economy rather than all economic activity in Turkey. The employer-employee records do not cover self-employment or public-sector employment, and the accounting files exclude firms that are not required to file formal accounts. Accordingly, our estimates measure adjustment within the formal private sector and do not capture employment responses that occur through informal work or self-employment.

Both the firm-level and individual-level analyses use observations from 2012 through 2018. The main firm-level sample consists of private firms that have non-missing accounting, employment, and firm-to-firm transaction records. We retain firms with at least five full-time-equivalent workers and require total sales, firm-to-firm sales, firm-to-firm purchases, and non-labor expenditure each to exceed 5,000 TL. We exclude public-sector entities and financial firms. We also exclude heavily regulated industries such as tobacco, energy, and pharmaceuticals, along with their related wholesale and retail industries. We exclude agriculture because informal employment is especially prevalent. We drop observations when firm-to-firm sales exceed accounting sales by more than 10 percent or when firm-to-firm purchases plus the wage bill exceed cost of sales plus operating expenditures by more than 10 percent. In each baseline year, we drop observations for continuing firms whose two-year growth in average daily wages, total days worked, sales, or non-labor expenditure falls in the top or bottom 1 percent for that measure. Appendix~\ref{app:data-cleaning} describes how we construct the variables and select the sample. Appendix Table~\ref{tab:data_descriptive_stats} reports descriptive statistics for the 2015 estimation sample.

Although not every firm appears in every data file, matched firms account for the bulk of economic activity. In 2015, 1.30 million employers appear in the SSI records, 1.15 million firms file accounts, and 714,000 appear in the firm-to-firm transaction data. 

We match 62 percent of firms filing accounts to the transaction records. These firms account for 94 percent of total reported sales. Similarly, we match 47 percent of employers to transaction records, who account for 92 percent of the total wage bill.

\section{Firm-Level Analysis}

\subsection{Measuring Direct and Network Exposure}
To measure differential exposure to the minimum-wage reform, we first define firm \(i\)’s direct exposure through its own wage distribution as follows:

\begin{equation}
\mathrm{Direct}_{it}
=
\frac{\sum_{\ell \in L_{it}} d_{\ell it}\,\max\{0,\mathrm{MW}_{2016}-w_{\ell it}\}}
{\sum_{\ell \in L_{it}} d_{\ell it} w_{\ell it}}
\end{equation}

\noindent
Here, \(\ell\) indexes workers employed by firm \(i\) at time \(t\), \(d_{\ell it}\) is the number of days worked, and \(w_{\ell it}\) is the worker's daily wage. The numerator sums each worker's shortfall from the 2016 minimum wage, weighted by days worked. Workers already earning at least the new minimum contribute zero. The denominator is the firm's total wage bill. As in \citet{card1994minimum}, \citet{draca2011minimum}, and \citet{dustmann2022reallocation}, multiplying \(\mathrm{Direct}_{it}\) by 100 gives the percentage increase in the wage bill needed to bring all workers up to the new minimum.\footnote{In 2016, employers could receive a social insurance credit of 3.33 TL per eligible day reported by the monthly deadline. For existing workplaces, eligible days were capped at the days reported for workers earning up to 85 TL per day in the same month of 2015. Our payroll records omit filing dates and credit amounts, so we cannot verify whether or how much each firm received. Our results are similar when we impute the full credit for all apparently eligible days for all three exposures.}

Analogously, firm \(i\)’s upstream exposure is the purchase-weighted average of its suppliers’ direct exposure and its downstream exposure is the sales-weighted average of its buyers’ direct exposure:

\begin{equation}
\mathrm{Upstream}_{it}
=
\sum_{s \in \mathcal{S}_{it}} \omega^{U}_{ist}\, \mathrm{Direct}_{st}
\end{equation}

\begin{equation}
\mathrm{Downstream}_{it}
=
\sum_{b \in \mathcal{B}_{it}} \omega^{DS}_{ibt}\, \mathrm{Direct}_{bt}
\end{equation}

\noindent
Here, \(\mathcal{S}_{it}\) is the set of firm \(i\)'s suppliers at time \(t\), and \(\mathcal{B}_{it}\) is the set of firm \(i\)'s buyers at time \(t\), with weights given by
\[
\omega^{U}_{ist}=\frac{P_{ist}}{\sum_{s' \in \mathcal{S}_{it}} P_{is't}}
\qquad\text{and}\qquad
\omega^{DS}_{ibt}=\frac{P_{bit}}{\sum_{b' \in \mathcal{B}_{it}} P_{b'it}},
\]
where \(P_{jkt}\) denotes the value of purchases by firm \(j\) from firm \(k\) at time \(t\). \(P_{ist}\) measures firm \(i\)'s purchases from supplier \(s\), and \(P_{bit}\) measures firm \(i\)'s sales to buyer \(b\). Thus, shocks to more important trading partners receive greater weight in the upstream and downstream exposure measures.\footnote{Other commonly used measured of network exposure like Leontief inverses depend on model-specific assumptions about the extent of price pass-through. The validity of such assumptions cannot be verified without price data.} 

\subsection{Empirical Strategy}
We use a difference-in-differences design with continuous exposure to the minimum-wage reform.\footnote{Our strategy extends the firm-level specification of \citet{dustmann2022reallocation} by including upstream and downstream exposure.} Within each two-year window, we compare growth across firms with different degrees of exposure. We then ask whether the growth gap associated with each exposure changed relative to the pre-reform window of 2012--2014.

Let \(t\) denote the starting year of a two-year window and \(g_{it}\) firm \(i\)'s growth from \(t\) to \(t+2\). We measure direct, upstream, and downstream exposure in year \(t\). Pooling all four starting years from 2012 through 2015, we estimate a single regression that includes all three exposures and their interactions with starting-year indicators.
\begingroup
\small
\begin{align}
&g_{it} = \alpha_{r(i),t} + \tau_{n(i),t} \notag\\
&\quad + \gamma_{2012}^{\mathrm{Direct}}\,\mathrm{Direct}_{it}
 + \sum_{a=2013}^{2015} \delta_a^{\mathrm{Direct}}\,
   \mathrm{Direct}_{it}\,\mathbf{1}\{t=a\} \notag\\
&\quad + \gamma_{2012}^{\mathrm{Upstream}}\,\mathrm{Upstream}_{it}
 + \sum_{a=2013}^{2015} \delta_a^{\mathrm{Upstream}}\,
   \mathrm{Upstream}_{it}\,\mathbf{1}\{t=a\} \label{eq:firm_level_strategy}\\
&\quad + \gamma_{2012}^{\mathrm{Downstream}}\,\mathrm{Downstream}_{it}
 + \sum_{a=2013}^{2015} \delta_a^{\mathrm{Downstream}}\,
   \mathrm{Downstream}_{it}\,\mathbf{1}\{t=a\}
 + \varepsilon_{it}. \notag
\end{align}
\endgroup

\noindent
The regression includes province-by-year and industry-by-year fixed effects.\footnote{While industry-by-year fixed effects can rule out between-industry compositional changes in the economy, our results are generally robust to using only year fixed effects.} The \(\gamma_{2012}\) coefficients measure how growth varied with each exposure in 2012--2014, holding the other two exposures fixed. The interaction coefficients \(\delta_a\) are the difference-in-differences estimates. For example, \(\delta_{2015}^{\mathrm{Upstream}}\) measures how much the growth gap associated with upstream exposure (having low-wage suppliers in the baseline year) widened or narrowed between 2012--2014 and 2015--2017, conditional on direct and downstream exposure. A causal interpretation requires that, absent the reform, this gap would have remained stable.

The reform took effect on January~1, 2016. The three sets of interaction coefficients therefore have distinct interpretations, each relative to the same pre-reform reference period, 2012--2014. The \textbf{2013--2015} window ends before the reform, so the 2013 interactions provide a placebo test of whether the relationship between exposure and subsequent growth was already changing. The placebos provide a transparent test of our identifying assumption that absent the reform, the relationship between exposure and future outcomes would have remained stable. The \textbf{2014--2016} window includes the first year under the new minimum wage. Our main estimates are the 2015 interactions, corresponding to the \textbf{2015--2017} window. We measure exposure in 2015, the year immediately before the reform, and follow firms through the first two years under the new wage floor.\footnote{We focus on two-year changes for both firms and workers because the 2013--2015 placebo lets us assess how well the 2012--2014 benchmark captures pre-reform differences in growth and whether there are signs of adjustment in anticipation of the reform. Since micro-data on workers are only available starting in 2012, 2012--2015 is the only three-year window that falls entirely before the reform. Our three-year estimates therefore compare 2015--2018 with 2012--2015 without a separate placebo. We report these estimates for all our main outcomes in Appendices~\ref{app:firm-additional} and~\ref{app:worker-additional}. Almost all have the same sign as their two-year counterparts, and they are generally larger in magnitude.}

\hyperref[tab:table_wages]{Table~\ref*{tab:table_wages}} reports estimates of equation~\eqref{eq:firm_level_strategy} for three outcomes: wage growth at the firm itself (column~1), at its suppliers (column~2), and at its buyers (column~3).\footnote{Supplier and buyer wage outcomes are transaction-weighted averages of wages among a firm's linked suppliers and buyers. We call these measures naive-wage increases because they combine wage changes among trading partners with changes in partner composition, rather than decomposing wage growth due to the policy or from upgrading to higher-wage trading partners, which we examine in \hyperref[sec:network_changes]{Section~\ref*{sec:network_changes}}.} In column~1, the 2012 direct-exposure coefficient for wage growth \(\widehat{\gamma}^{\mathrm{Direct}}_{2012}\) is 0.05, showing that firms with greater Direct exposure already experienced faster wage growth in 2012--2014, before the reform. After accounting for this baseline relationship, the 2015--2017 interaction coefficient on Direct exposure, \(\widehat{\delta}^{\mathrm{Direct}}_{2015}\), is 0.414, implying that the wage-growth gap between firms differing by 10 percentage points in Direct exposure widened by 4.1 percentage points relative to 2012--2014, as opposed to only 0.5 percentage points in the 2013--2015 placebo window. 

The baseline coefficient for Direct exposure on supplier wages is \(-0.216\), indicating that supplier wages grew more slowly at firms with greater Direct exposure even before the reform. This relationship changed little in 2015--2017: the estimated change in the coefficient is \(-0.013\) and is statistically insignificant. The corresponding change for buyer wages is also small, at \(-0.028\).

For Upstream and Downstream exposure, the largest wage responses appear among the firm's trading partners. Relative to 2012--2014, a 10 percentage point difference in Upstream exposure predicts a 5.45 percentage point widening of the supplier-wage growth gap in 2015--2017. The corresponding figure for Downstream exposure and buyer wages is 5.02 percentage points. For both exposures, the estimates for the other wage outcomes and the corresponding placebo estimates are smaller in magnitude. Even though low-wage firms tend to trade with one another, wage growth responds most strongly where each measure places the initial wage shortfall: at the firm for Direct exposure, at its suppliers for Upstream exposure, and at its buyers for Downstream exposure. Appendix Table~\ref{tab:main_babs_3diff_wage_npy} shows the same pattern over three years.

\input{tables/wages_2diff_n.tex}

\subsection{Effects on Firm Outcomes}
\label{sec:firm_outcomes}

\hyperref[tab:table_wages]{Table~\ref*{tab:table_wages}} shows how wages at firms and their trading partners respond to direct, upstream, and downstream exposure. We now use the same empirical strategy to show how different firm outcomes respond to these channels, and discuss potential mechanisms. \hyperref[fig:2diff_all_main]{Figure~\ref*{fig:2diff_all_main}} shows how firms adjusted their labor input, wage bill, sales, materials spending, and how their probability of exit changed. Each panel reports estimates for one type exposure, controlling for the other two. The orange circles show the 2013–2015 placebo estimates and the blue squares show the 2015–2017 estimates, both relative to 2012–2014. Appendix Table~\ref{tab:main_babs_2diff_figure2_npy} reports the two-year estimates shown in Figure~\ref{fig:2diff_all_main}, and Appendix Table~\ref{tab:main_babs_3diff_figure2_npy} reports the corresponding three-year estimates. We include exiting firms in this subsection as well taking their growth to be -1\footnote{Exit is an indicator equal to one if the firm is absent at \(t+2\), so the exit estimates are expressed in probability units.}, so the results here are best interpreted as the sum of changes on the intensive and extensive margins.

\subsubsection{Direct Exposure}

We find direct exposure to the minimum wage policy shrinks employment, as directly exposed firms hire less labor than their non-directly exposed counterparts. The coefficient for growth in labor units demanded is -0.186, which, when divided by the wage coefficient, gives an own-wage elasticity (OWE) of $\frac{-0.186}{0.41}=-0.45$, which is in line with similar papers in the literature\footnote{\citet{dustmann2022reallocation} finds an OWE of -0.26, while \citet{harasztosi2019} report an implied employment elasticity with respect to workers' own wage of -0.18 (SE 0.03). \citet{dube2024minimum} provide a broader review of minimum-wage elasticities.}. Importantly, upstream and downstream measures are not only important on their own, as controlling for them changes the estimates for direct exposure. Appendix Table~\ref{tab:gaponly_all} shows that the implied own-wage elasticity is larger in magnitude, about \(-0.56\), when upstream and downstream exposure are omitted (see Appendix Table~\ref{tab:gaponly_3diff_npy} for the three-year estimates). For example, if low-wage firms tend to have a disproportionately higher likelihood of having low-wage buyers\footnote{\citet{demir2024oring} document assortative matching by wages in Turkey's production network.}, then omitting downstream exposure will overstate the magnitude of the own-wage elasticity. Therefore, even for researchers who are not interested in production networks, we find accounting for them causes significant differences in evaluating labor market policy. The negative own-wage elasticity is still less than one in absolute value, however, which results in aggregate payments to labor going up in affected firms, consistent with the total effect on the wage bill being positive.

Firms also contract on the product market. The 2015--2017 direct-exposure estimates imply that a firm with a 10 percentage point larger own minimum-wage gap experiences about 0.6 percentage point lower sales growth and materials growth, relative to the pre-policy benchmark. This is consistent with a model where firms pass-through their labor cost increases to their prices, reducing the demand for their goods. While \citet{harasztosi2019} find that exposed firms experienced higher sales and non-labor spending, they similarly emphasize that minimum-wage shocks are absorbed through product-market margins, with stronger negative effects in sectors where passing costs through to consumers was harder, such as tradable and exporting industries.

\subsubsection{Upstream Exposure}

Upstream exposure captures the effect of a wage shock faced by a firm's suppliers. Firms connected to more exposed suppliers contract along several margins. Comparing otherwise similar firms, a firm whose supplier base has a 10 percentage point larger wage-bill shortfall relative to the new minimum wage experiences about 1.6 percentage points lower sales and materials purchases growth\footnote{The 2013–2015 upstream estimates for sales and materials spending are about 40 percent as large as the corresponding 2015–2017 estimates and have the same sign. Because the earlier window includes the late-2015 announcement, these movements could reflect anticipation or changes in exposure-related growth unrelated to the reform. The supplier-wage, firm-exit, and trading-share results in the following sections provide complementary evidence consistent with supplier-side transmission, as do our analogous three-year results for this exact specification.}, 0.6 percentage point lower growth in days worked, and a 0.47 percentage point higher two-year exit probability. These patterns are consistent with an input-cost shock transmitted through the production network: when suppliers face higher labor costs, their buyers reduce output even when those buyers are not themselves directly exposed to the minimum wage.

This supplier channel is important because it extends the incidence of the minimum wage beyond firms with low-wage workers. The estimates show that minimum-wage policy can affect labor demand and product-market activity at firms whose exposure comes through their input suppliers, instead of their own wage bill. Therefore, even for economists who are only interested in disemployment, accounting for firm-to-firm trade is crucial.\footnote{These results generalize \citet{tan2021minimum}, which studies South Africa's 2013 agricultural minimum-wage hike and finds that firms in industries more dependent on agricultural inputs experienced larger declines in assets, sales, and employment. We use firm-specific supplier exposure instead of industry-level, and are able to measure each supplier's wage-bill shortfall.}

\subsubsection{Downstream Exposure}

Downstream cost shocks affect firms through demand, unlike direct and upstream increases which operate as cost increases. Exposed buyers face higher labor costs, and change their demand for inputs, which affects the focal firm through the demand it receives from those buyers.

Firms connected to more exposed buyers contract along several margins. Comparing otherwise similar firms, a firm whose buyer base has a 10 percentage point larger wage-bill shortfall relative to the new minimum wage experiences about 1.3 percentage point lower sales and materials expenditure growth, with 1.2 percentage point lower growth in days worked, and a 0.26 percentage point higher two-year exit probability.

The buyer channel is important because it shows that minimum-wage incidence travels not only from upstream through input costs but also from downstream through demand. To our knowledge, this is the first evidence that minimum-wage shocks propagate through buyer-supplier links by reducing demand for upstream firms whose own workers and suppliers are not directly exposed to the wage floor. Firms can reduce employment even when they are not directly exposed through their own wage bill and are not facing higher-cost suppliers.

The three types of exposures produce distinct patterns of input adjustment. Relative to 2012–2014, a 10 percentage point difference in Direct exposure predicts a 1.9 percentage point decline in the days-worked growth gap and a 0.6 percentage point decline in the materials-spending growth gap. With Upstream exposure, the ranking reverses: the gap falls by 0.6 percentage points for days worked and by 1.7 percentage points for materials spending. These patterns are consistent with input substitution as firms substitute away precisely from the input that gets more expensive.\footnote{An alternative avenue for firms to shift their input composition is through imports. In Appendix Table~\ref{tab:trade-intensity}, we report the same results for direct and indirect intensity of imports and exports.} With Downstream exposure, the estimates are similar across days worked, materials spending, and sales, at \(-1.2\), \(-1.3\), and \(-1.3\) percentage points, respectively. This pattern is consistent with weakened demand: as buyers reduce their orders, the focal firm cuts back both inputs, but has no reason to adjust its input mix.

\newpage
\begin{landscape}

\thispagestyle{empty}
\LandscapePageNumber
\begin{center}
\makebox[\linewidth][c]{%
\includegraphics[width=1.16\linewidth,height=0.76\textheight,keepaspectratio]{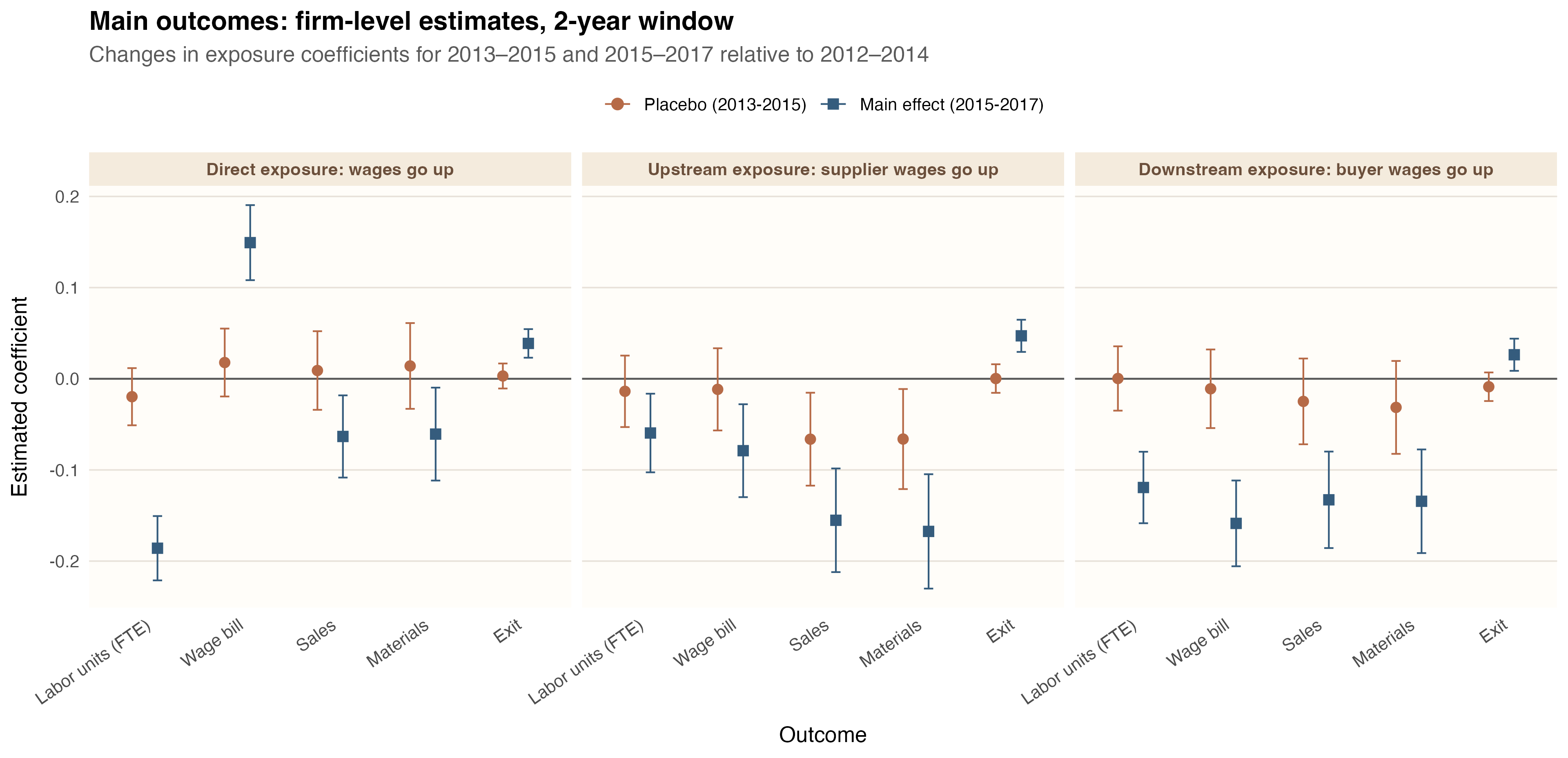}%
}
\captionof{figure}{Two-year changes in firm outcomes by exposure}
\label{fig:2diff_all_main}
\begin{minipage}{0.96\linewidth}
\footnotesize
\textit{Notes.} For each exposure \(k\), orange circles show how much its coefficient changed in 2013--2015 relative to 2012--2014 (\(\delta^k_{2013}\), placebo). Blue squares show the corresponding change in 2015--2017 relative to 2012--2014 (\(\delta^k_{2015}\)). Estimates are from equation~\eqref{eq:firm_level_strategy}, with regressions weighted by log baseline sales. Vertical bars show 95 percent confidence intervals. Appendix Table~\ref{tab:main_babs_2diff_figure2_npy} reports the estimates.
\end{minipage}
\end{center}
\end{landscape}
\newpage

\subsection{Reallocation in the Goods Market}
\label{sec:network_changes}

This subsection asks whether the minimum-wage shock changed firms' trading relationships. The earlier results show that more exposed firms contract; the question here is whether surviving firms also re-sort toward different kinds of suppliers and buyers. We measure this re-sorting in two ways. First, we repeat the estimation strategy used in \hyperref[sec:firm_outcomes]{Section~\ref*{sec:firm_outcomes}}, this time focusing on the focal firm's share in their trading partners' firm-to-firm purchases and sales. Second, we investigate whether surviving firms shifted toward trading partners that were paying higher wages before the policy was implemented.

These measures show whether exposure through suppliers or buyers shifts business across firms, even when the focal firm has little direct exposure to the minimum wage.

\subsubsection{Changes in Buyer and Supplier Shares}

We re-estimate equation~\eqref{eq:firm_level_strategy} using each of the two partner shares as the outcome. \hyperref[tab:partner_shares_2diff]{Table~\ref*{tab:partner_shares_2diff}} reports the results for a firm's share of its buyers' firm-to-firm purchases (column~1) and its share of its suppliers' firm-to-firm sales (column~2).

\input{tables/partner_shares_2diff.tex}
\FloatBarrier

We find that when the focal firm is more exposed to wage increases themselves (Direct), both shares fall more for firms with greater direct exposure. Their buyers shift their input mix away from the firm, and the focal firm reduces its demand from its suppliers. Similarly, when a firm's supplier faces wage increases (Upstream), both shares fall. Both of these results are consistent with input cost increases being passed through to consumers. Direct shocks would increase the price of labor while upstream costs would increase the price of materials, reducing relative demand for the focal firm, and its input demand.

Downstream exposure also reduces the focal firm’s share of its buyers’ purchases. One possible explanation is that the focal firm supplies inputs used alongside low-wage labor, so buyers facing higher wages cut purchases of those inputs more sharply than they cut purchases from other suppliers. The two-year estimate for the focal firm’s share of its suppliers’ sales is negative but statistically insignificant.\footnote{The three-year results in \hyperref[tab:partner_shares_3diff_npy]{Appendix Table~\ref*{tab:partner_shares_3diff_npy}} show a statistically significant decline in this share as well.}

\subsubsection{Changes in Trading-Partner Composition}

We next ask whether more exposed firms that survived shifted toward trading partners that had paid higher wages before the reform. The exercise is different from the naive supplier- and buyer-wage outcomes reported in \hyperref[tab:table_wages]{Table~\ref*{tab:table_wages}}, which combine wage growth among existing partners with changes in the composition of partners. Here, we hold partner wages fixed at their baseline values, so the measure captures changes in whom the firm trades with and how much it trades with each partner.

We construct upgrading measures by comparing each firm's suppliers and buyers in year \(t\) with those it trades with two years later, using year-\(t\) wages for both sets of partners.

The supplier measure asks whether firm \(i\) shifted purchases toward suppliers that paid higher wages at baseline. Let \(W_{st}\) be the mean daily wage paid by supplier \(s\) in year \(t\). Using the purchase shares from the upstream exposure equation, the two-year change in supplier wage composition is
\[
g^{U}_{it}
=
\frac{\sum_{s\in\mathcal{S}_{i,t+2}} \omega^{U}_{is,t+2}\,W_{st}}
     {\sum_{s\in\mathcal{S}_{it}} \omega^{U}_{ist}\,W_{st}}-1.
\]
Both sums use the same baseline wages. The measure is zero for a firm that buys from the same suppliers in the same proportions in both years, even if its total spending changes. The measure is positive when higher-wage suppliers account for a larger share of the firm's purchases two years later, which could be due to shifting purchases to suppliers whose relative prices did not increase, exit of low-wage suppliers, or adding new high baseline-wage suppliers.

Similarly, the buyer measure asks whether the firm shifted sales toward buyers that paid higher wages at baseline. Let \(W_{bt}\) be the mean daily wage paid by buyer \(b\) in year \(t\). Using the sales shares from the downstream exposure equation, the two-year change in buyer wage composition is
\[
g^{DS}_{it}
=
\frac{\sum_{b\in\mathcal{B}_{i,t+2}} \omega^{DS}_{ib,t+2}\,W_{bt}}
     {\sum_{b\in\mathcal{B}_{it}} \omega^{DS}_{ibt}\,W_{bt}}-1.
\]

We also construct a 2-digit-industry-wage version of each measure. In both equations, we replace each partner’s own wage with the employment-weighted mean wage in that partner’s two-digit industry in year \(t\). These measures show whether the firm shifted purchases or sales toward partners in higher-wage industries.

\hyperref[tab:network_2diff]{Table~\ref*{tab:network_2diff}} reports estimates from equation~\eqref{eq:firm_level_strategy} for each of the four outcomes. Firms with greater upstream exposure shifted purchases toward suppliers that had paid higher wages at baseline. Relative to 2012–2014, a 10 percentage point difference in upstream exposure predicts a 2.15 percentage point larger increase in the purchase-weighted mean of suppliers’ baseline wages in 2015–2017 (column 1).

Columns~3--4 of \hyperref[tab:network_2diff]{Table~\ref*{tab:network_2diff}} describe buyers. Relative to 2012--2014, a 10 percentage point difference in downstream exposure predicts a 1.50 percentage point larger increase in the sales-weighted mean of buyers' baseline wages in 2015--2017 (column~3). 

The estimates are much smaller when we use industry mean wages, suggesting that firms shifted toward higher-wage trading partners mainly within industries.\footnote{\hyperref[tab:network_3diff]{Appendix Table~\ref*{tab:network_3diff}} reports the corresponding three-year wage composition estimates.}

A drawback of this measure is that it can only be defined for firms that survived the reform. Because greater exposure also predicts exit, the firms that remain in the sample may differ in how their trading relationships would have evolved absent the reform. For example, if firms already able to shift toward higher-wage suppliers were more likely to survive a supplier shock, the estimates could overstate the extent to which that shock induced the shift. The shift toward higher-wage trading partners among survivors is consistent with the evidence from the broader sample, which includes exiting firms: more directly exposed firms experienced slower growth in sales and materials purchases (\hyperref[fig:2diff_all_main]{Figure~\ref*{fig:2diff_all_main}}) and accounted for smaller shares of their buyers' purchases and their suppliers' sales (\hyperref[tab:partner_shares_2diff]{Table~\ref*{tab:partner_shares_2diff}}).

\enlargethispage{\baselineskip}
\begin{table}[!htbp]
\centering
\caption{Two-year changes in trading-partner wage composition}
\label{tab:network_2diff}
\small
\setlength{\tabcolsep}{4pt}
\renewcommand{\arraystretch}{0.92}
\resizebox{\textwidth}{!}{%
\begin{tabular}{lcccc}
\toprule
\toprule
 & \multicolumn{2}{c}{Supplier composition} & \multicolumn{2}{c}{Buyer composition} \\
\cmidrule(lr){2-3} \cmidrule(lr){4-5}
 & \shortstack{Firm mean\\wage} & \shortstack{Industry mean\\wage} & \shortstack{Firm mean\\wage} & \shortstack{Industry mean\\wage} \\
 & (1) & (2) & (3) & (4) \\
\midrule
\textit{Main effect: 2015--2017} &  &  &  &  \\
Direct exposure & -0.002 & 0.005 & -0.018$^{**}$ & 0.000 \\
 & (0.009) & (0.003) & (0.009) & (0.004) \\
Supplier exposure & 0.215$^{***}$ & 0.009$^{**}$ & 0.003 & 0.012$^{**}$ \\
 & (0.011) & (0.004) & (0.012) & (0.005) \\
Buyer exposure & -0.007 & -0.000 & 0.150$^{***}$ & 0.003 \\
 & (0.010) & (0.004) & (0.011) & (0.005) \\
\addlinespace[0.35em]
\textit{Intermediate effect: 2014--2016} &  &  &  &  \\
Direct exposure & 0.015$^{*}$ & 0.001 & -0.007 & 0.006 \\
 & (0.008) & (0.003) & (0.009) & (0.004) \\
Supplier exposure & 0.085$^{***}$ & -0.010$^{**}$ & -0.001 & 0.004 \\
 & (0.010) & (0.004) & (0.011) & (0.005) \\
Buyer exposure & 0.000 & -0.000 & 0.043$^{***}$ & -0.012$^{***}$ \\
 & (0.009) & (0.004) & (0.010) & (0.004) \\
\addlinespace[0.35em]
\textit{Placebo: 2013--2015} &  &  &  &  \\
Direct exposure & 0.023$^{***}$ & 0.001 & 0.001 & 0.004 \\
 & (0.008) & (0.003) & (0.009) & (0.004) \\
Supplier exposure & 0.052$^{***}$ & -0.006 & 0.002 & 0.004 \\
 & (0.010) & (0.004) & (0.010) & (0.004) \\
Buyer exposure & 0.002 & -0.002 & 0.038$^{***}$ & -0.001 \\
 & (0.009) & (0.004) & (0.010) & (0.004) \\
\addlinespace[0.35em]
\textit{Baseline: 2012-2014} &  &  &  &  \\
Direct exposure & -0.146$^{***}$ & -0.016$^{***}$ & -0.125$^{***}$ & -0.023$^{***}$ \\
 & (0.006) & (0.002) & (0.006) & (0.003) \\
Supplier exposure & 0.676$^{***}$ & 0.064$^{***}$ & -0.069$^{***}$ & -0.008$^{**}$ \\
 & (0.007) & (0.003) & (0.007) & (0.003) \\
Buyer exposure & -0.117$^{***}$ & -0.012$^{***}$ & 0.565$^{***}$ & 0.089$^{***}$ \\
 & (0.006) & (0.002) & (0.007) & (0.003) \\
\addlinespace[1em]
Number of observations & 426,022 & 427,300 & 421,864 & 423,564 \\
\midrule
\midrule
Industry $\times$ year fixed effects & $\checkmark$ & $\checkmark$ & $\checkmark$ & $\checkmark$ \\
Province $\times$ year fixed effects & $\checkmark$ & $\checkmark$ & $\checkmark$ & $\checkmark$ \\
\bottomrule
\bottomrule
\end{tabular}%
}

\vspace{0.45em}
\begin{minipage}{\linewidth}
\scriptsize
\textit{Notes.} The 2012--2014 panel reports the baseline exposure coefficients \(\gamma^k_{2012}\) from equation~\eqref{eq:firm_level_strategy}. For each later window, \(\delta^k_a\) measures how much the coefficient on exposure \(k\) changed relative to 2012--2014. Partner wages are held at their starting-year values as trading partners and transaction shares change. Columns~2 and~4 use the mean wage in the partner's two-digit industry. The sample includes surviving firms. Regressions are weighted by log baseline sales. Standard errors are in parentheses. \(^{*}p<0.10\), \(^{**}p<0.05\), and \(^{***}p<0.01\).
\end{minipage}
\end{table}

\FloatBarrier

\subsection{Heterogeneity in Firm Responses}

\subsubsection{By Firm Size}

We re-estimate equation (4) adding interactions with employment size, allowing the coefficients on own exposure, supplier exposure, and buyer exposure to vary by firm employment. Employment bins are defined by the number of workers at baseline: Bin 1 contains firms with fewer than 11 workers, Bin 2 contains firms with 11 to 50 workers, and Bin 3 contains firms with 51 to 500 workers. These regressions additionally include employment-bin-by-year fixed effects. 

\hyperref[tab:bins_wages]{Appendix Table~\ref*{tab:bins_wages}} shows the three exposures result in wage increases in the expected direction for each employment bin, mirroring our findings in \hyperref[tab:table_wages]{Table~\ref*{tab:table_wages}}, though the biggest firms faced slightly lower wage increases as a result of direct exposure. 

Directly exposed firms saw slower growth in days worked in all three size bins (\hyperref[tab:bins_ext]{Appendix Table~\ref*{tab:bins_ext}}). In 2015–2017 relative to 2012–2014, a 10 percentage point difference in direct exposure predicted 1.4 percentage points less growth in days worked among small firms, 2.0 among medium-sized firms, and 1.8 among large firms. Direct exposure also causes the clearest increase in exit among medium-sized firms.

For firms with more exposed suppliers, the largest estimated declines in sales and materials spending occurred among medium-sized firms. The decline in days worked grew with firm size, and exit rose in all three bins. For firms with more exposed buyers, the largest estimated declines in sales and materials spending occurred among small firms. Days worked fell in all three bins, with the largest estimated relative decline among large firms. 

We believe these results emphasize the importance of accounting for the role of the goods market in propagating minimum wage shocks. In monopsonistic models of the minimum wage, bigger firms need to pay higher wages, and are mechanically less exposed to wage floors. Even in such models, supplier and buyer exposure can change the incidence of the minimum wage due to how intensely these firms source from low-wage trading partners, which we document here.

\subsubsection{By Industry}

We also repeat this empirical strategy for broad industry groups. Section~\ref{app:industry} of the appendix reports the results for manufacturing by type of goods produced (\hyperref[fig:industry-goods]{Figure~\ref*{fig:industry-goods}}), and for services by knowledge intensity (\hyperref[fig:industry-services]{Figure~\ref*{fig:industry-services}}). \hyperref[tab:industry-subgroups]{Appendix Table~\ref*{tab:industry-subgroups}} lists the industries in each group.

In services, the clearest adjustment was in labor input at firms directly exposed to the minimum wage, which was true in both knowledge-intensive and less knowledge-intensive services. Knowledge-intensive services were affected less by buyer and supplier exposure, though these estimates are more imprecise.

Manufacturing responses closely mirror Figure 2, though there is substantial variation in different subgroups. Notably, among producers of consumer durables, supplier exposure predicted large declines in sales and materials spending, while direct exposure predicted increases in both. The buyer-exposure estimates were imprecise, which could be explained by firm-to-firm trade being a less important part of these firms' sales.

While these differences can partly be explained by how easy it is for firms to find new buyers and suppliers, they could also be driven by substitutability of inputs. For example, \citet{harasztosi2019} find evidence that more exposed firms substituted capital for labor after Hungary raised its minimum wage. When exposed buyers raise prices, the resulting fall in output reduces their demand for capital at a given input mix. If substitution from labor toward capital offsets this scale effect, firms producing capital-goods need not lose sales as a result of buyer-exposure, a pattern that we observe.

\section{Worker-Level Analysis}

We complement the firm-level analysis with worker-level specifications that follow individuals over time. The section has two goals. First, we adapt the worker-level wage-bin design in \citet{dustmann2022reallocation}, grouping workers by pre-policy wage bins to trace how wage and employment outcomes change across the parts of the wage distribution most exposed to the reform. 

Second, we assign workers the direct, upstream, and downstream exposure of their baseline employer, in a similar vein as \citet{autor2014trade} assign trade exposure based on a worker’s initial industry. We then ask whether otherwise similar workers experienced different outcomes depending on their baseline employer’s exposure to the reform.

\subsection{Incidence across the Baseline Wage Distribution}

We ask how wage growth and employment outcomes over the next two years vary with a worker's starting wage. In each starting year \(t\) from 2012 through 2015, we group workers into four bins based on their real daily wage that year.\footnote{Wage bin 1 includes workers earning below the new minimum wage, with baseline real daily wages up to 56 TL. Wage bin 2 covers workers between 56 and 96 TL, wage bin 3 covers workers between 96 and 136 TL, and wage bin 4 includes workers between 136 and 175 TL.} Let \(B_{ikt}\) equal one if worker \(i\) is in bin \(k\) in year \(t\), and zero otherwise. For each outcome \(y^2_{it}\), measured from \(t\) to \(t+2\), we pool observations across all four wage bins and starting years and estimate\footnote{After comparing each wage bin with its own pre-reform benchmark,
\citet{dustmann2022reallocation} also use higher-wage workers as a comparison
group to remove common changes in economic conditions. In our setting, even
workers earning well above the new minimum may face a change in labor demand
if the reform raises their employer's input costs. We therefore report each
bin's change relative to 2012--2014. These estimates
describe how outcomes evolved across the wage distribution. Attributing a
bin's entire change to the reform requires that, absent the reform, its
two-year outcome would have followed its pre-reform benchmark.}
\begin{equation}
y^2_{it}
= \sum_{k=1}^{4} B_{ikt}
  \left[
    \gamma_{2012}^{(k)}
    + \sum_{a=2013}^{2015} \delta_a^{(k)} \mathbf{1}\{t=a\}
  \right]
  + X_{it}'\beta + \varepsilon_{it}.
\label{eq:worker_wage_bins}
\end{equation}
\noindent
Each panel of \hyperref[tab:table_individual_wage_bins]{Table~\ref*{tab:table_individual_wage_bins}} corresponds to one wage bin \(k\). The first row reports \(\gamma_{2012}^{(k)}\), the bin's baseline coefficient for 2012--2014. Each subsequent row reports \(\delta_a^{(k)}\), the difference between the two-year outcome for workers who started in that bin in year \(a\) and the outcome for workers who started in the same bin in 2012, holding observables fixed.\footnote{The controls include the worker's age and age squared, along with indicators for the worker's sex and the baseline employer's province and two-digit industry.}

Similar to our firm-level strategy, the 2013--2015 window falls entirely before the reform and serves as a placebo. The 2014--2016 window includes the reform year, and 2015--2017 is our main comparison.
\input{tables/table_individual_wage_bins.tex}
\clearpage

The two-year estimates first show that the reform had the expected wage incidence along the baseline wage distribution. The 2013--2015 placebo coefficients are economically small across bins, while the post-reform coefficients rise sharply at the bottom of the wage distribution. In the 2015--2017 window, log wage outpaces its pre-reform growth by 0.133 for workers in wage bin 1 (under the new minimum wage) and by 0.069 for workers in wage bin 2 (slightly higher than the new minimum wage), compared with 0.019 and 0.025 in bins 3 and 4, each measured relative to their corresponding 2012--2014 bin-specific benchmark. Wage gains are therefore concentrated among workers initially below or close to the new minimum wage, with smaller gains relative to the pre-reform benchmark in the higher wage bins, mirroring the findings of \citet{cengiz2019effect} and \citet{dustmann2022reallocation}.

The employment responses move in the opposite direction. The 2-year exit probability rises by 2.7 percentage points for wage bin 1 and 1.6 percentage points for wage bin 2, while growth in days worked\footnote{Growth in days worked is -1 for exiting workers, so this variable covers both the effect of exiting (extensive margin) and reduced days worked for those staying employed (intensive margin).} falls by 2.6 and 1.5 percentage points, respectively. These magnitudes attenuate as we move into higher wage bins. Appendix Table~\ref{tab:worker_wage_bins_3year} reports the corresponding three-year estimates by baseline wage bin.

\FloatBarrier

\subsection{Worker Responses to Employer and Network Exposure}

We next apply the same timing structure at the worker level, assigning each worker the direct, upstream, and downstream exposure of their baseline employer in year \(t\). Outcomes are measured over the following two years. As above, the 2012 coefficients absorb baseline sorting and mean reversion, the 2013 coefficients serve as placebos, and the 2014 and 2015 coefficients capture differential changes as the economy moves closer to, and then into, the reform period. Relative to the firm-level specification, these regressions additionally control for worker observables by year\footnote{We interact the worker's sex, age, age squared, and log real daily wage at baseline with baseline-year indicators. As in the firm-level specification, we include separate province-by-year and two-digit industry-by-year fixed effects.}, so the variation comes from comparing observably similar workers employed in firms with different exposure.

Let \(i\) denote worker \(\ell\)'s employer in baseline year \(t\). We write \(\mathrm{Direct}^{-\ell}_{it}\) for the firm's direct exposure after excluding worker \(\ell\)'s contribution to the wage shortfall. For each two-year worker outcome \(y^2_{\ell t}\), we estimate
\begingroup
\small
\begin{align}
&y^2_{\ell t} = \alpha_{r(i),t} + \tau_{n(i),t} + X_{\ell t}'\beta_t \notag\\
&\quad + \gamma_{2012}^{\mathrm{Direct}}\,\mathrm{Direct}^{-\ell}_{it}
 + \sum_{a=2013}^{2015} \delta_a^{\mathrm{Direct}}\,
   \mathrm{Direct}^{-\ell}_{it}\,\mathbf{1}\{t=a\} \notag\\
&\quad + \gamma_{2012}^{\mathrm{Upstream}}\,\mathrm{Upstream}_{it}
 + \sum_{a=2013}^{2015} \delta_a^{\mathrm{Upstream}}\,
   \mathrm{Upstream}_{it}\,\mathbf{1}\{t=a\} \label{eq:worker_network_exposure}\\
&\quad + \gamma_{2012}^{\mathrm{Downstream}}\,\mathrm{Downstream}_{it}
 + \sum_{a=2013}^{2015} \delta_a^{\mathrm{Downstream}}\,
   \mathrm{Downstream}_{it}\,\mathbf{1}\{t=a\}
 + \varepsilon_{\ell t}. \notag
\end{align}
\endgroup

\noindent
Standard errors are clustered at the baseline employer. The coefficients \(\gamma_{2012}\) capture the 2012--2014 exposure-outcome relationship, while the \(\delta_a\) coefficients show how that relationship changes in later two-year windows relative to 2012--2014. Thus, the 2013--2015 coefficients provide the placebo comparison and the 2015--2017 coefficients are the main post-policy estimates.

\input{tables/table_individual_labor.tex}
\input{tables/table_individual_wages.tex}

Column~1 of \hyperref[tab:table_individual_labor]{Table~\ref*{tab:table_individual_labor}} shows that growth in days worked slowed more for workers whose baseline employers were more exposed. From 2012--2014 to 2015--2017, workers at firms with 10 percentage points greater direct exposure saw their relative growth in days worked fall by 0.59 percentage points. The corresponding declines for supplier and buyer exposure were 0.31 and 0.52 percentage points. Workers were also less likely to remain with their baseline employer, most clearly for supplier exposure (column~2). For the same exposure difference, the separation gap widened by 0.94 percentage points for supplier exposure and by 0.38 points for buyer exposure. The estimate for direct exposure was small and statistically insignificant (0.13 points). These patterns are consistent with the slower relative growth in total days worked at more exposed firms documented in Section~3. At three-years\footnote{Appendix Table~\ref{tab:worker_labor_3year} reports the three-year estimates for growth in days worked and separation from the baseline employer, comparing 2015--2018 with 2012--2015.}, the separation gap still widens with supplier and buyer exposure, while the direct-exposure for growth in days worked and exit are smaller in magnitude, suggesting that temporary frictions in finding a new formal job may account for part of the short-run employment decline. 

Columns~3 and~4 decompose separation into exits from formal employment and employment at another firm. For direct exposure, the gap in formal-sector exit widened by 0.53 percentage points, while the gap in employment at another firm fell by 0.40 points, with little net change in separation. For supplier exposure, 0.27 percentage points of the 0.94-point increase in the separation gap came from formal-sector exit and 0.67 from employment at another firm. For buyer exposure, the exit gap widened by 0.49 percentage points, with little evidence of a change in employment at another firm.

For workers still in formal employment two years later, \hyperref[tab:table_individual_wages]{Table~\ref*{tab:table_individual_wages}} compares baseline mean wages at their original and destination firms and at those firms’ suppliers and buyers. Section 3.4 uses baseline wages to track how firms shift purchases and sales across trading partners. Here we follow workers across employers, comparing the baseline mean wage of the destination firm with that of the original firm in column 1. For workers who stayed with the same firm, the difference is zero. For those who moved, it shows how much more or less their new employer paid on average than their old employer did in the baseline year. Columns 2 and 3 make the same comparison for the two firms’ baseline suppliers and buyers, respectively. Appendix Table~\ref{tab:worker_wages_3year} reports the corresponding estimates for workers followed over three years.

Once the 2012--2014 differences are netted out, the 2013 placebo coefficients are generally small but significant for some cases. Interestingly, in all three cases, where workers moved lines up with the source of their original employers. Those who worked in low-wage firms (high direct exposure) switched to higher-wage firms, but not firms with higher wage buyers or suppliers. Similarly, workers who worked in firms with low supplier (buyer) wages switched to firms with higher-wage suppliers (buyers), but only modestly higher buyer (supplier) wages. A caveat is that these shifts toward higher-wage destinations describe workers still in formal employment two years later and could partly reflect disproportionate exit from formal employment among workers who would otherwise have stayed at more exposed firms.

\FloatBarrier

\section{Conclusion}

This paper provides a comprehensive assessment of how a large minimum-wage increase affects firms and workers when firms are connected through production networks. We study Turkey's 2016 reform using linked administrative data on workers, firm accounts, and firm-to-firm transactions. Directly exposed firms raise wages but contract along several margins: employment, sales, material purchases, and probability of survival all decline. The effects of the reform extend beyond firms whose own workers initially earned low wages. Firms at baseline sourcing from more exposed suppliers reduce their use of labor and intermediate inputs, consistent with the transmission of higher input costs. Firms at baseline more connected to exposed buyers also contract, consistent with a decline in demand from customers facing higher labor costs.

Network effects have significant implications for the incidence of minimum-wage policy. First, a firm's response depends not only on its own wage distribution but also on its position in the production network. Even when firms face the same wage floor and have similar direct exposure, their responses can differ with the exposure of their suppliers and buyers. Estimates that classify firms using only their own wage-bill exposure can misattribute network-induced employment changes to wage increases. 

Worker-level results show wage gains are concentrated among workers initially at the bottom of the wage distribution, but they are accompanied by weaker formal employment attachment. Formal-sector exit rose more among workers whose initial employers were more exposed. Among workers still formally employed two years later, direct exposure predicted a shift toward higher-wage employers, while supplier and buyer exposure predicted shifts toward employers with higher-wage suppliers and buyers, respectively.

The difference-in-differences strategies at the firm or worker level in this paper cannot identify cannot identify the reform’s aggregate effects. This paper establishes a necessary starting point for that exercise by documenting how goods and labor markets jointly adjust to a higher minimum wage by relative differences among firms and their workers.

\bibliography{references}

\clearpage

\appendix
\setcounter{table}{0}
\setcounter{figure}{0}
\numberwithin{table}{section}
\numberwithin{figure}{section}
\renewcommand{\thetable}{\thesection.\arabic{table}}
\renewcommand{\thefigure}{\thesection.\arabic{figure}}
\section*{Appendix}
\section{Data Construction and Sample Selection}
\label{app:data-cleaning}

Using the administrative records described in Section~2, we construct separate firm-level and individual-level analysis samples.

\subsection{Firm-Level Sample}

The firm-level panel links the registry and annual accounts to the VAT-based firm-to-firm transactions and employer--employee records by firm and year. We express monetary variables in 2015 TL. When a firm has multiple accounting records in the same year, we retain the record with the largest reported sales. We exclude worker records with missing daily wages or zero employment days. We construct firm-level labor variables from the quarterly records for workers aged 18--45.\footnote{This restriction is due to a sharp break in the coverage of retired workers in 2017.} Wages are converted into labor costs by accounting for the employer's social-security contribution (about 17.5\%), and we annualize reported earnings and days worked to obtain the wage bill and employment measured in worker-days.

The main accounting outcomes are sales and expenditure on materials. Because non-labor expenditure is not reported separately\footnote{We do not use recorded firm-to-firm purchases as our measure of non-labor expenditure because transactions below the reporting threshold are unobserved, potentially creating measurement error at the firm level. Nevertheless, the measures align closely in the aggregate: after aggregating both to the four-digit industry level, the mean absolute discrepancy between firm-to-firm purchases and non-labor expenditure is approximately 3 percent.}, we define
\[
\mathrm{Materials}_{it}
=\max\{\mathrm{CostOfSales}_{it}+\mathrm{OperatingCosts}_{it}
-\mathrm{WageBill}_{it}\mbox{\footnotemark},0\}.
\]
\footnotetext{The wage bill covers workers aged 18--45. Compensation for workers outside this range remains in measured materials spending. If this residual compensation responds differently to direct and supplier exposure, it can affect the comparison of materials spending and days worked. Using the aggregate wage bill here instead does not meaningfully change our results for outcomes related to materials expenditure.}
We aggregate the transaction records to seller--buyer--year observations, and sum across partners to obtain each firm's sales to and purchases from other firms. Direct, upstream, and downstream exposure are defined as in Section~3. The upstream and downstream measures use transaction-value weights among linked suppliers and buyers for which direct exposure is observed.

We retain private firms with at least five full-time-equivalent workers and observed transactions with both suppliers and buyers. We restrict the sample to manufacturing and services. We exclude agriculture, forestry, and fishing; mining; utilities; construction; finance and insurance; public administration; education; health and social work; arts, recreation, and personal services; household activities; and extraterritorial organizations. We additionally exclude tobacco, petroleum and energy, and pharmaceuticals, together with the related wholesale and retail industries. We drop firms whose sales, firm-to-firm sales, firm-to-firm purchases, and materials are below 5,000 TL for a given year. 

We keep firms with nonmissing baseline wages, employment, sales, firm-to-firm sales and purchases, the wage bill, and all three exposure measures. We also impose two accounting-consistency conditions. We drop an observation if firm-to-firm sales exceed accounting sales by more than 10 percent or if firm-to-firm purchases plus the wage bill exceed the sum of cost of sales and operating costs by more than 10 percent.

We measure firm outcomes over two and three years. We classify a firm as having exited by \(t+2\) when its wage, sales, firm-to-firm purchase, and firm-to-firm sales records are all missing in that year. If only a subset of these records is missing, we exclude the baseline observation. 

Before applying the remaining sample restrictions, we remove non-exit observations in the bottom or top percentile of the baseline-year distributions of two-year wage, employment, sales, or materials growth (around more than 900\% for each outcome). After fixing the sample, we winsorize the remaining continuous outcomes at the first and ninety-ninth percentiles within baseline year among firms observed at \(t+2\).

Table~\ref{tab:data_descriptive_stats} reports descriptive statistics for the firm-level estimation sample in 2015.

\input{tables/table_descriptive_stats.tex}
\FloatBarrier

\subsection{Individual-Level Sample}

The individual-level panel uses June employer--employee records from 2012 through 2018. We retain workers first observed before 2016, and require workers to be aged 18–45 at baseline, have a valid sex code, and have at least 16 days of employment reported across all jobs in June of the baseline year. We exclude records with zero employment days or missing daily wages and workers whose recorded daily wage ever falls below 90 percent of the minimum wage of that year.

We classify a worker as having exited formal employment if the worker is absent from the June wage records two or three years after baseline. Wage growth and destination-employer characteristics are therefore defined only when the required future record is observed, while growth in days worked is set to \(-1\) for workers who exit formal employment.

The employer-exposure analysis assigns workers the direct, upstream, and downstream exposure of their baseline employer, as defined in Section~3. We calculate direct exposure after subtracting the worker’s own wage shortfall from the firm’s total shortfall and the worker’s earnings from its wage bill. The main regressions use two-year outcomes. Within each baseline year, we winsorize continuous wage, days-worked, and destination-employer outcomes at the first and ninety-ninth percentiles, leaving the formal-exit value of days-worked growth unchanged.

\clearpage
\section{Additional Firm-Level Results}
\label{app:firm-additional}

\subsection{Wage Responses and Firm Outcomes}
\input{tables/main_babs_3diff_wage_npy_table.tex}
\clearpage
\input{tables/main_babs_2diff_figure2_npy_table.tex}
\clearpage
\input{tables/main_babs_3diff_figure2_npy_table.tex}
\FloatBarrier

\subsection{Direct Exposure Alone}
\label{app:gap-only}

\begin{table}[!htbp]
\centering
\caption{Two-year changes in firm outcomes with direct exposure only}
\label{tab:gaponly_all}
\small
\setlength{\tabcolsep}{4pt}
\renewcommand{\arraystretch}{0.92}
\resizebox{\textwidth}{!}{%
\begin{tabular}{lccccc}
\toprule
\toprule
& Wage & Sales & Days & Materials & Exit \\
\midrule
\input{tables/gaponly_all.tex}
\end{tabular}
}

\vspace{0.45em}
\begin{minipage}{0.92\textwidth}
\footnotesize
\textit{Notes.} Equation~\eqref{eq:firm_level_strategy} is estimated with direct exposure alone. The 2012--2014 panel reports the baseline coefficient \(\gamma^{\mathrm{Direct}}_{2012}\). For each later window, \(\delta^{\mathrm{Direct}}_a\) measures how much the direct-exposure coefficient changed relative to 2012--2014. Wage growth is measured among surviving firms. The other columns include exiting firms. Regressions are weighted by log baseline sales. Standard errors are in parentheses. \(^{*}p<0.10\), \(^{**}p<0.05\), and \(^{***}p<0.01\).
\end{minipage}
\end{table}

\input{tables/gaponly_3diff_npy_table.tex}

Tables~\ref{tab:gaponly_all} and~\ref{tab:gaponly_3diff_npy} report the two- and three-year estimates, respectively. The GAP-only specification delivers the same qualitative picture as the full model---own exposure raises wages and lowers days worked, sales, and materials, while raising exit, with small placebo coefficients. The 2015--2017 wage coefficient is nearly unchanged, 0.410 versus 0.414 in the full specification, but the relative effect on employment is stronger. The implied OWE accordingly moves from \(-0.186/0.414=-0.45\) to \(-0.228/0.410=-0.56\) and the larger Direct-only elasticity comes entirely from the employment margin. 
\FloatBarrier

\clearpage
\subsection{Import and Export Intensity}
\label{app:trade-intensity}

\input{tables/trade_intensity_2diff.tex}

\clearpage
\subsection{Reallocation Across Buyers and Suppliers}
\label{app:network_composition_3diff}

\input{tables/partner_shares_3diff_npy_table.tex}
\clearpage

\begin{table}[!htbp]
\centering
\caption{Three-year changes in trading-partner wage composition}
\label{tab:network_3diff}
\small
\setlength{\tabcolsep}{4pt}
\renewcommand{\arraystretch}{0.92}
\resizebox{\textwidth}{!}{%
\begin{tabular}{lcccc}
\toprule
\toprule
 & \multicolumn{2}{c}{Supplier composition} & \multicolumn{2}{c}{Buyer composition} \\
\cmidrule(lr){2-3} \cmidrule(lr){4-5}
 & \shortstack{Firm mean\\wage} & \shortstack{Industry mean\\wage} & \shortstack{Firm mean\\wage} & \shortstack{Industry mean\\wage} \\
 & (1) & (2) & (3) & (4) \\
\midrule
\textit{Main effect: 2015--2018} &  &  &  &  \\
Direct exposure & -0.009 & 0.010$^{**}$ & -0.038$^{***}$ & -0.001 \\
 & (0.010) & (0.004) & (0.011) & (0.005) \\
Supplier exposure & 0.252$^{***}$ & 0.008$^{*}$ & 0.022$^{*}$ & 0.005 \\
 & (0.013) & (0.005) & (0.013) & (0.006) \\
Buyer exposure & -0.000 & -0.000 & 0.175$^{***}$ & -0.010$^{**}$ \\
 & (0.012) & (0.005) & (0.012) & (0.005) \\
\addlinespace[0.35em]
\textit{Baseline: 2012-2015} &  &  &  &  \\
Direct exposure & -0.170$^{***}$ & -0.020$^{***}$ & -0.141$^{***}$ & -0.022$^{***}$ \\
 & (0.007) & (0.003) & (0.007) & (0.003) \\
Supplier exposure & 0.825$^{***}$ & 0.081$^{***}$ & -0.085$^{***}$ & -0.007$^{*}$ \\
 & (0.008) & (0.003) & (0.008) & (0.004) \\
Buyer exposure & -0.151$^{***}$ & -0.018$^{***}$ & 0.665$^{***}$ & 0.109$^{***}$ \\
 & (0.007) & (0.003) & (0.008) & (0.003) \\
\addlinespace[1em]
Number of observations & 399,185 & 400,604 & 394,996 & 396,998 \\
\midrule
\midrule
Industry $\times$ year fixed effects & $\checkmark$ & $\checkmark$ & $\checkmark$ & $\checkmark$ \\
Province $\times$ year fixed effects & $\checkmark$ & $\checkmark$ & $\checkmark$ & $\checkmark$ \\
\bottomrule
\bottomrule
\relax %
\end{tabular}%
}

\vspace{0.45em}
\begin{minipage}{0.92\textwidth}
\footnotesize
\textit{Notes.} In the three-year version of equation~\eqref{eq:firm_level_strategy}, the 2012--2015 panel reports the baseline exposure coefficients \(\gamma^k_{2012}\). The 2015--2018 panel reports how much each coefficient changed relative to 2012--2015 (\(\delta^k_{2015}\)). Partner wages are held at their starting-year values as trading partners and transaction shares change. Columns~2 and~4 use the mean wage in the partner's two-digit industry. The sample includes surviving firms. Standard errors are in parentheses. \(^{*}p<0.10\), \(^{**}p<0.05\), and \(^{***}p<0.01\).
\end{minipage}
\end{table}

\clearpage
\begin{landscape}
\thispagestyle{empty}
\LandscapePageNumber
\subsection{Heterogeneity by Firm Size and Industry}
\subsubsection{By Firm Size}
\label{app:employment-bins}

\begin{center}
\begin{minipage}{\linewidth}
\centering
\captionof{table}{Two-year wage outcomes by baseline firm size}
\label{tab:bins_wages}
{\scriptsize
\setlength{\tabcolsep}{2pt}
\renewcommand{\arraystretch}{0.76}
\scalebox{0.78}{%
\begin{tabular}{lccccccccc}
\toprule
\toprule
 & \multicolumn{3}{c}{Wage} & \multicolumn{3}{c}{Supplier wage} & \multicolumn{3}{c}{Buyer wage} \\
\cmidrule(lr){2-4} \cmidrule(lr){5-7} \cmidrule(lr){8-10}
 & Bin 1 & Bin 2 & Bin 3 & Bin 1 & Bin 2 & Bin 3 & Bin 1 & Bin 2 & Bin 3 \\
\midrule
\input{tables/bins_wages.tex}
\end{tabular}%
}

\vspace{0.25em}
\begin{minipage}{0.78\linewidth}
\scriptsize
\textit{Notes.} The exposure terms in equation~\eqref{eq:firm_level_strategy} are interacted with baseline employment bins. The 2013--2015, 2014--2016, and 2015--2017 panels report changes relative to each bin's own 2012--2014 exposure coefficient. Each outcome is estimated in one unweighted regression pooling surviving firms across bins. Standard errors are in parentheses. \(^{*}p<0.10\), \(^{**}p<0.05\), and \(^{***}p<0.01\).
\end{minipage}
}
\end{minipage}
\end{center}
\end{landscape}
\clearpage

\begin{landscape}
\thispagestyle{empty}
\LandscapePageNumber
\begin{center}
\captionof{table}{Two-year changes in firm outcomes and exit by baseline firm size}
\label{tab:bins_ext}
{\scriptsize
\setlength{\tabcolsep}{2pt}
\renewcommand{\arraystretch}{0.88}
\resizebox{0.90\linewidth}{!}{%
\begin{tabular}{lcccccccccccc}
\toprule
\toprule
 & \multicolumn{3}{c}{Sales} & \multicolumn{3}{c}{Days} & \multicolumn{3}{c}{Materials} & \multicolumn{3}{c}{Exit} \\
\cmidrule(lr){2-4} \cmidrule(lr){5-7} \cmidrule(lr){8-10} \cmidrule(lr){11-13}
 & Bin 1 & Bin 2 & Bin 3 & Bin 1 & Bin 2 & Bin 3 & Bin 1 & Bin 2 & Bin 3 & Bin 1 & Bin 2 & Bin 3 \\
\midrule
\input{tables/bins_ext.tex}
\end{tabular}%
}

\vspace{0.4em}
\begin{minipage}{0.94\linewidth}
\footnotesize
\textit{Notes.} The exposure terms in equation~\eqref{eq:firm_level_strategy} are interacted with baseline employment bins. The 2013--2015, 2014--2016, and 2015--2017 panels report changes relative to each bin's own 2012--2014 exposure coefficient. Each outcome is estimated in one unweighted regression pooling firms across bins. Standard errors are in parentheses. \(^{*}p<0.10\), \(^{**}p<0.05\), and \(^{***}p<0.01\).
\end{minipage}
}
\end{center}
\end{landscape}
\clearpage

\begin{landscape}
\thispagestyle{empty}
\LandscapePageNumber
\subsubsection{By Industry}
\label{app:industry}
\enlargethispage{3\baselineskip}
\vspace*{\fill}
\begin{center}
\makebox[\linewidth][c]{\includegraphics[width=1.18\linewidth]{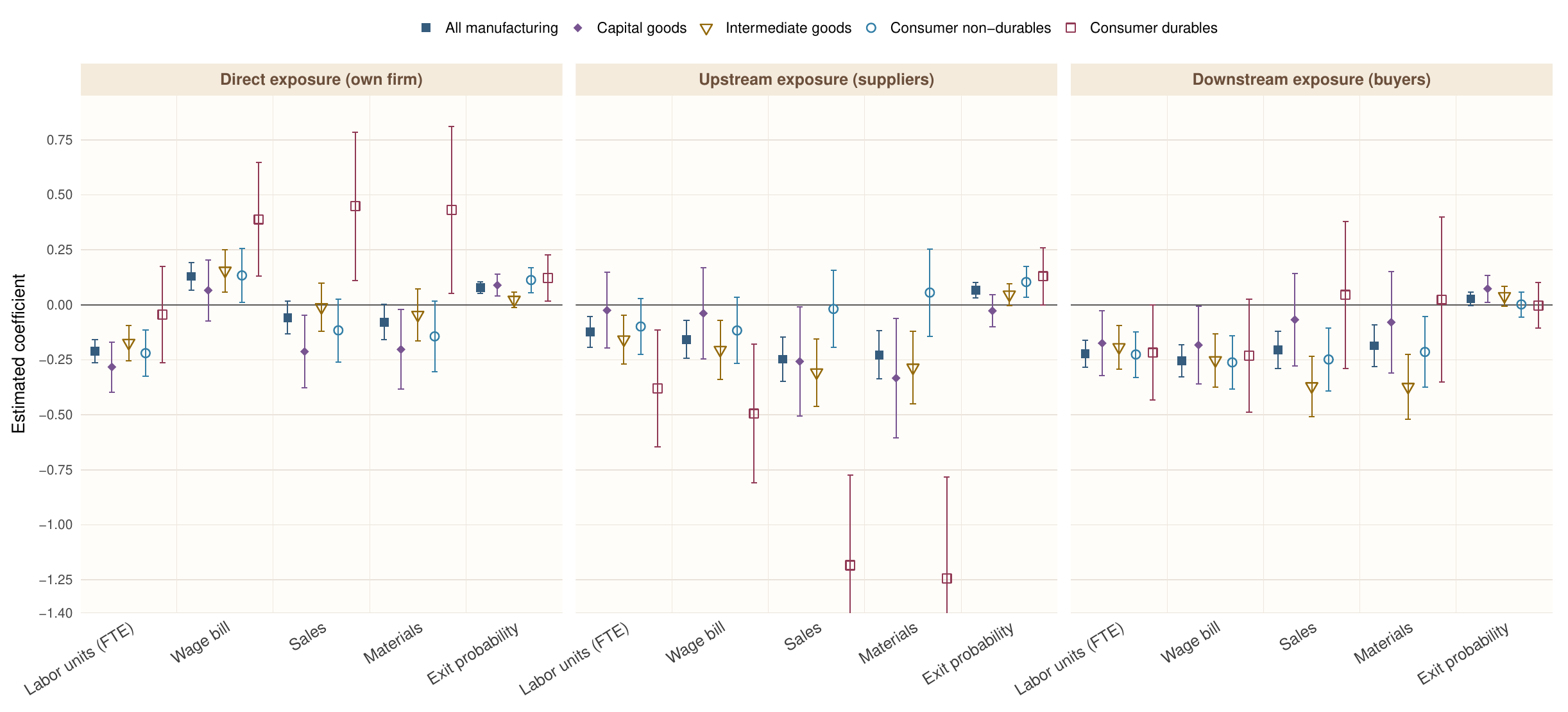}}
\captionof{figure}{Two-year changes in manufacturing firm outcomes by type of goods produced}
\label{fig:industry-goods}
\begin{minipage}{0.96\linewidth}
\footnotesize
\textit{Notes.} For each exposure \(k\), the points show how much its coefficient changed in 2015--2017 relative to 2012--2014 (\(\delta^k_{2015}\)). Separate regressions for all manufacturing firms and for each goods group use the exposure terms of equation~\eqref{eq:firm_level_strategy}, include province-by-year fixed effects, and are weighted by log baseline sales. Vertical bars show 95 percent confidence intervals. In the upstream exposure panel, the intervals for sales and materials among consumer durables producers extend below the plotted limit of \(-1.4\).
\end{minipage}
\end{center}
\vspace*{\fill}

\newpage
\thispagestyle{empty}
\LandscapePageNumber
\enlargethispage{3\baselineskip}
\vspace*{\fill}
\begin{center}
\makebox[\linewidth][c]{\includegraphics[width=1.18\linewidth]{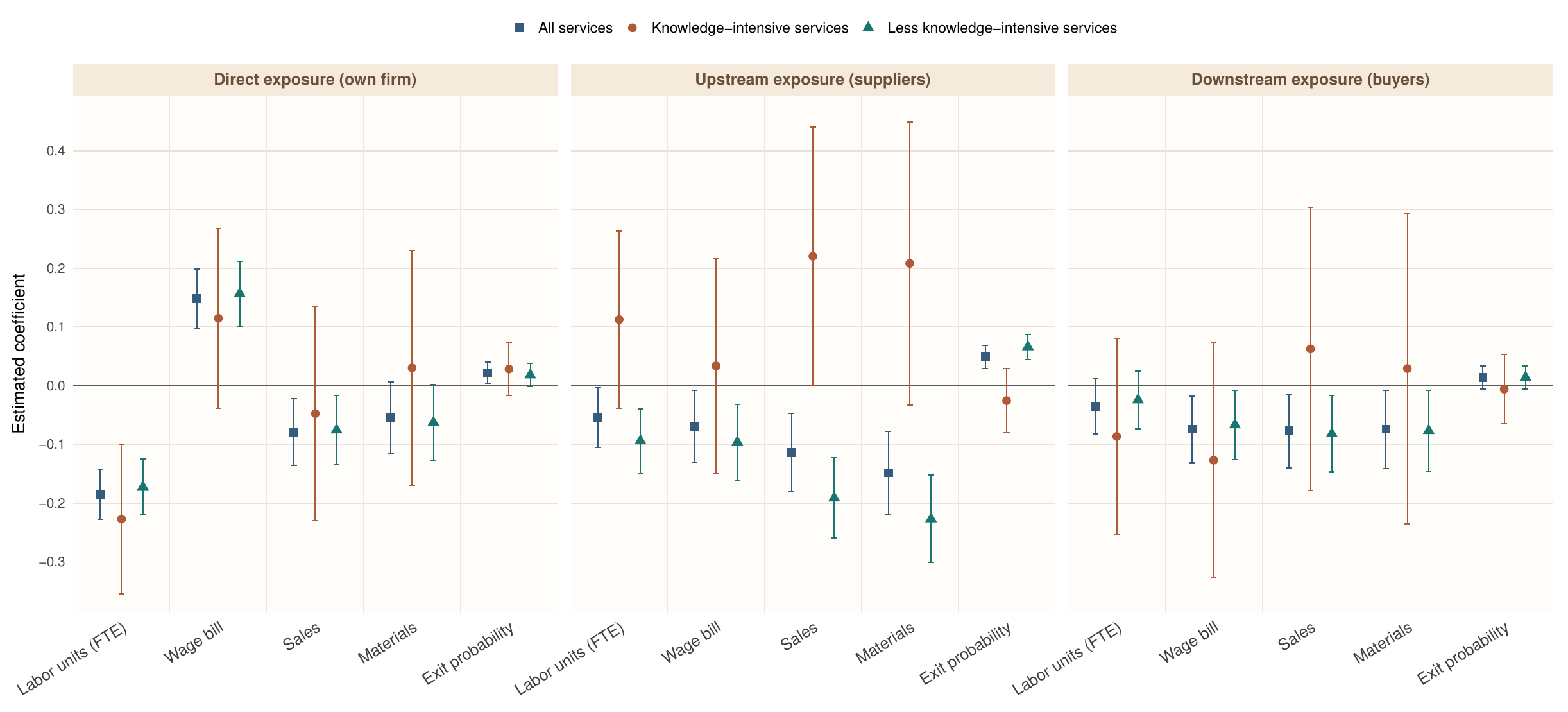}}
\captionof{figure}{Two-year changes in service firm outcomes by knowledge intensity}
\label{fig:industry-services}
\begin{minipage}{0.96\linewidth}
\footnotesize
\textit{Notes.} For each exposure \(k\), the points show how much its coefficient changed in 2015--2017 relative to 2012--2014 (\(\delta^k_{2015}\)). Separate regressions for all service firms and for each knowledge-intensity group use the exposure terms of equation~\eqref{eq:firm_level_strategy}, include province-by-year fixed effects, and are weighted by log baseline sales. Vertical bars show 95 percent confidence intervals.
\end{minipage}
\end{center}
\vspace*{\fill}
\end{landscape}

\input{tables/industry_subgroups.tex}

\clearpage
\section{Additional Worker-Level Results}
\label{app:worker-additional}

\input{tables/table_individual_wage_bins_3year.tex}
\clearpage

\input{tables/table_individual_labor_3year.tex}
\clearpage
\input{tables/table_individual_wages_3year.tex}

\end{document}

%% file: tables/wages_2diff_n.tex
\begin{table}[!htbp]
\centering
\captionsetup{justification=centering}
\caption{Two-year wage growth at firms and their trading partners}
\label{tab:table_wages}
\begin{threeparttable}
\footnotesize
\setlength{\tabcolsep}{4pt}
\begin{tabular*}{\textwidth}{@{\extracolsep{\fill}}lccc@{}}
\toprule
\toprule
 & Wage & Supp. wage, naive & Buyer wage, naive \\
 & (1) & (2) & (3) \\
\midrule
\textit{Main effect: 2015--2017} &  &  &  \\
Direct & 0.414$^{***}$ & -0.013 & -0.028$^{**}$ \\
 & (0.005) & (0.013) & (0.014) \\
Upstream & -0.003 & 0.545$^{***}$ & -0.073$^{***}$ \\
 & (0.006) & (0.016) & (0.017) \\
Downstream & -0.020$^{***}$ & -0.103$^{***}$ & 0.502$^{***}$ \\
 & (0.006) & (0.015) & (0.016) \\
\addlinespace[0.35em]
\textit{Intermediate effect: 2014--2016} &  &  &  \\
Direct & 0.508$^{***}$ & 0.024$^{**}$ & 0.012 \\
 & (0.005) & (0.012) & (0.013) \\
Upstream & 0.003 & 0.480$^{***}$ & -0.014 \\
 & (0.006) & (0.015) & (0.016) \\
Downstream & -0.011$^{**}$ & -0.040$^{***}$ & 0.456$^{***}$ \\
 & (0.005) & (0.013) & (0.015) \\
\addlinespace[0.35em]
\textit{Placebo: 2013--2015} &  &  &  \\
Direct & 0.047$^{***}$ & 0.024$^{**}$ & 0.003 \\
 & (0.004) & (0.012) & (0.013) \\
Upstream & 0.005 & 0.060$^{***}$ & -0.014 \\
 & (0.005) & (0.014) & (0.015) \\
Downstream & -0.012$^{**}$ & -0.007 & 0.046$^{***}$ \\
 & (0.005) & (0.013) & (0.014) \\
\addlinespace[0.35em]
\textit{Baseline: 2012--2014} &  &  &  \\
Direct & 0.050$^{***}$ & -0.216$^{***}$ & -0.215$^{***}$ \\
 & (0.003) & (0.008) & (0.009) \\
Upstream & -0.069$^{***}$ & 1.033$^{***}$ & -0.017 \\
 & (0.004) & (0.010) & (0.011) \\
Downstream & -0.050$^{***}$ & -0.080$^{***}$ & 0.907$^{***}$ \\
 & (0.003) & (0.009) & (0.010) \\
\addlinespace[1em]
Number of observations & 428,674 & 427,225 & 423,908 \\
\midrule
\midrule
Industry $\times$ year fixed effects & $\checkmark$ & $\checkmark$ & $\checkmark$ \\
Province $\times$ year fixed effects & $\checkmark$ & $\checkmark$ & $\checkmark$ \\
\bottomrule
\bottomrule
\end{tabular*}
\begin{tablenotes}[flushleft]
\scriptsize
\item \textit{Notes.} The 2012--2014 panel reports the baseline exposure coefficients \(\gamma^k_{2012}\) from equation~\eqref{eq:firm_level_strategy}. For each later window, \(\delta^k_a\) measures how much the coefficient on exposure \(k\) changed relative to 2012--2014. The sample includes firms observed at both ends of the window. Regressions are weighted by log baseline sales. Standard errors are in parentheses. \(^{*}p<0.10\), \(^{**}p<0.05\), and \(^{***}p<0.01\).
\end{tablenotes}
\end{threeparttable}
\end{table}

%% file: tables/partner_shares_2diff.tex
\begin{table}[!htbp]
\centering
\captionsetup{justification=centering}
\caption{Two-year changes in firms' shares of buyers' purchases and suppliers' sales}
\label{tab:partner_shares_2diff}
\begin{threeparttable}
\footnotesize
\setlength{\tabcolsep}{4pt}
\begin{tabular*}{\textwidth}{@{\extracolsep{\fill}}lcc@{}}
\toprule
\toprule
 & Share of buyers' purchases & Share of suppliers' sales \\
 & (1) & (2) \\
\midrule
\textit{Main effect: 2015--2017} &  &  \\
Direct & -0.029$^{***}$ & -0.034$^{***}$ \\
 & (0.008) & (0.008) \\
Upstream & -0.045$^{***}$ & -0.063$^{***}$ \\
 & (0.011) & (0.010) \\
Downstream & -0.023$^{**}$ & -0.016 \\
 & (0.010) & (0.010) \\
\addlinespace[0.35em]
\textit{Intermediate effect: 2014--2016} &  &  \\
Direct & -0.031$^{***}$ & -0.031$^{***}$ \\
 & (0.008) & (0.008) \\
Upstream & -0.009 & -0.009 \\
 & (0.010) & (0.010) \\
Downstream & 0.007 & -0.003 \\
 & (0.009) & (0.009) \\
\addlinespace[0.35em]
\textit{Placebo: 2013--2015} &  &  \\
Direct & -0.007 & -0.009 \\
 & (0.008) & (0.008) \\
Upstream & -0.001 & 0.006 \\
 & (0.009) & (0.009) \\
Downstream & 0.016$^{*}$ & 0.006 \\
 & (0.009) & (0.009) \\
\addlinespace[0.35em]
\textit{Baseline: 2012--2014} &  &  \\
Direct & -0.002 & 0.000 \\
 & (0.006) & (0.006) \\
Upstream & -0.057$^{***}$ & -0.152$^{***}$ \\
 & (0.007) & (0.006) \\
Downstream & -0.069$^{***}$ & -0.001 \\
 & (0.006) & (0.006) \\
\addlinespace[1em]
Number of observations & 447,734 & 447,734 \\
\midrule
\midrule
Industry $\times$ year fixed effects & $\checkmark$ & $\checkmark$ \\
Province $\times$ year fixed effects & $\checkmark$ & $\checkmark$ \\
\bottomrule
\bottomrule
\end{tabular*}
\begin{tablenotes}[flushleft]
\scriptsize
\item \textit{Notes.} The 2012--2014 panel reports the baseline exposure coefficients \(\gamma^k_{2012}\) from equation~\eqref{eq:firm_level_strategy}. For each later window, \(\delta^k_a\) measures how much the coefficient on exposure \(k\) changed relative to 2012--2014. Buyer shares are averaged using the firm's sales to each buyer, and supplier shares using its purchases from each supplier. Regressions are weighted by log baseline sales. Standard errors are in parentheses. \(^{*}p<0.10\), \(^{**}p<0.05\), and \(^{***}p<0.01\).
\end{tablenotes}
\end{threeparttable}
\end{table}

%% file: tables/table_individual_wage_bins.tex
\begin{table}[!t]
\centering
\caption{Two-year wage and employment outcomes by starting-wage bin}
\label{tab:table_individual_wage_bins}
\begin{threeparttable}
\begingroup
\scriptsize
\setlength{\tabcolsep}{4pt}
\renewcommand{\arraystretch}{0.92}
\begin{tabular*}{\linewidth}{@{\extracolsep{\fill}}lccc@{}}
\toprule
\toprule
& Wage & Days & Exit \\
& (1) & (2) & (3) \\
\midrule
\multicolumn{4}{l}{\textit{Panel A: Wage bin 1}} \\
2012--2014 (Baseline) & 0.064$^{***}$ & -1.272$^{***}$ & 1.244$^{***}$ \\
 & $(0.007)$ & $(0.008)$ & $(0.007)$ \\
2013--2015 (Placebo) & 0.008$^{***}$ & -0.008$^{***}$ & 0.008$^{***}$ \\
 & $(0.001)$ & $(0.001)$ & $(0.001)$ \\
2014--2016 (Intermediate effect) & 0.183$^{***}$ & -0.036$^{***}$ & 0.034$^{***}$ \\
 & $(0.001)$ & $(0.001)$ & $(0.001)$ \\
2015--2017 (Main effect) & 0.133$^{***}$ & -0.026$^{***}$ & 0.027$^{***}$ \\
 & $(0.001)$ & $(0.001)$ & $(0.001)$ \\
\addlinespace[0.12em]
\multicolumn{4}{l}{\textit{Panel B: Wage bin 2}} \\
2012--2014 (Baseline) & -0.025$^{***}$ & -1.213$^{***}$ & 1.189$^{***}$ \\
 & $(0.007)$ & $(0.009)$ & $(0.007)$ \\
2013--2015 (Placebo) & 0.009$^{***}$ & -0.010$^{***}$ & 0.010$^{***}$ \\
 & $(0.003)$ & $(0.002)$ & $(0.002)$ \\
2014--2016 (Intermediate effect) & 0.082$^{***}$ & -0.026$^{***}$ & 0.024$^{***}$ \\
 & $(0.004)$ & $(0.002)$ & $(0.002)$ \\
2015--2017 (Main effect) & 0.069$^{***}$ & -0.015$^{***}$ & 0.016$^{***}$ \\
 & $(0.003)$ & $(0.002)$ & $(0.002)$ \\
\addlinespace[0.12em]
\multicolumn{4}{l}{\textit{Panel C: Wage bin 3}} \\
2012--2014 (Baseline) & -0.068$^{***}$ & -1.205$^{***}$ & 1.182$^{***}$ \\
 & $(0.008)$ & $(0.009)$ & $(0.008)$ \\
2013--2015 (Placebo) & 0.004 & 0.000 & 0.000 \\
 & $(0.006)$ & $(0.003)$ & $(0.003)$ \\
2014--2016 (Intermediate effect) & 0.041$^{***}$ & -0.008$^{***}$ & 0.007$^{***}$ \\
 & $(0.007)$ & $(0.003)$ & $(0.003)$ \\
2015--2017 (Main effect) & 0.019$^{***}$ & -0.006$^{**}$ & 0.008$^{***}$ \\
 & $(0.005)$ & $(0.003)$ & $(0.003)$ \\
\addlinespace[0.12em]
\multicolumn{4}{l}{\textit{Panel D: Wage bin 4}} \\
2012--2014 (Baseline) & -0.078$^{***}$ & -1.199$^{***}$ & 1.175$^{***}$ \\
 & $(0.008)$ & $(0.009)$ & $(0.008)$ \\
2013--2015 (Placebo) & 0.005 & -0.002 & 0.003 \\
 & $(0.005)$ & $(0.003)$ & $(0.003)$ \\
2014--2016 (Intermediate effect) & 0.038$^{***}$ & -0.004 & 0.006$^{***}$ \\
 & $(0.006)$ & $(0.004)$ & $(0.002)$ \\
2015--2017 (Main effect) & 0.025$^{***}$ & -0.004 & 0.007$^{***}$ \\
 & $(0.005)$ & $(0.003)$ & $(0.002)$ \\
\midrule
Number of observations & 17,481,514 & 22,133,792 & 22,133,792 \\
\bottomrule
\bottomrule
\end{tabular*}
\endgroup

\begin{tablenotes}[flushleft]
\scriptsize
\item \textit{Notes.} Within each wage bin \(k\), the 2012--2014 row reports the baseline coefficient \(\gamma_{2012}^{(k)}\) from equation~\eqref{eq:worker_wage_bins}. For each later window, \(\delta_a^{(k)}\) measures how much the outcome changed for workers in that bin relative to 2012--2014. The wage column includes workers with an observed wage at both dates. Standard errors are clustered at the baseline employer and shown in parentheses. \(^{*}p<0.10\), \(^{**}p<0.05\), and \(^{***}p<0.01\).
\end{tablenotes}
\end{threeparttable}
\end{table}

%% file: tables/table_individual_labor.tex
\begin{table}[!htbp]
\centering
\caption{Two-year worker employment outcomes by employer and network exposure}
\label{tab:table_individual_labor}
\begin{threeparttable}
\footnotesize
\setlength{\tabcolsep}{2pt}
\renewcommand{\arraystretch}{0.93}
\begin{tabular*}{\textwidth}{@{\extracolsep{\fill}}lcccc@{}}
\toprule
\toprule
 & & & \multicolumn{2}{c}{Components of separation} \\
\cmidrule(lr){4-5}
 & \shortstack{Growth in\\days worked} & \shortstack{Separation from\\baseline employer} & \shortstack{Formal-sector\\exit} & \shortstack{Employment at\\another firm} \\
& (1) & (2) & (3) & (4) \\
\midrule
\multicolumn{5}{@{}l}{\textit{Main effect: 2015--2017}} \\
Direct exposure & -0.059$^{***}$ & 0.013 & 0.053$^{***}$ & -0.040$^{***}$ \\
 & (0.008) & (0.017) & (0.007) & (0.015) \\
Supplier exposure & -0.031$^{***}$ & 0.094$^{***}$ & 0.027$^{**}$ & 0.067$^{***}$ \\
 & (0.012) & (0.024) & (0.011) & (0.022) \\
Buyer exposure & -0.052$^{***}$ & 0.038$^{*}$ & 0.049$^{***}$ & -0.012 \\
 & (0.010) & (0.021) & (0.010) & (0.020) \\
\addlinespace[0.35em]
\multicolumn{5}{@{}l}{\textit{Intermediate effect: 2014--2016}} \\
Direct exposure & -0.009 & -0.027$^{*}$ & 0.009 & -0.036$^{***}$ \\
 & (0.007) & (0.014) & (0.007) & (0.013) \\
Supplier exposure & -0.041$^{***}$ & 0.041$^{**}$ & 0.038$^{***}$ & 0.004 \\
 & (0.010) & (0.019) & (0.010) & (0.017) \\
Buyer exposure & -0.024$^{**}$ & 0.010 & 0.021$^{**}$ & -0.012 \\
 & (0.010) & (0.020) & (0.009) & (0.018) \\
\addlinespace[0.35em]
\multicolumn{5}{@{}l}{\textit{Placebo: 2013--2015}} \\
Direct exposure & -0.001 & -0.016 & -0.002 & -0.014 \\
 & (0.006) & (0.012) & (0.006) & (0.011) \\
Supplier exposure & -0.012 & 0.026 & 0.011 & 0.015 \\
 & (0.009) & (0.016) & (0.009) & (0.015) \\
Buyer exposure & -0.003 & -0.010 & 0.005 & -0.015 \\
 & (0.008) & (0.016) & (0.008) & (0.016) \\
\addlinespace[0.35em]
\multicolumn{5}{@{}l}{\textit{Baseline: 2012--2014}} \\
Direct exposure & -0.047$^{***}$ & -0.039$^{***}$ & 0.042$^{***}$ & -0.081$^{***}$ \\
 & (0.005) & (0.013) & (0.004) & (0.012) \\
Supplier exposure & -0.116$^{***}$ & 0.276$^{***}$ & 0.113$^{***}$ & 0.163$^{***}$ \\
 & (0.006) & (0.016) & (0.006) & (0.015) \\
Buyer exposure & -0.036$^{***}$ & 0.007 & 0.036$^{***}$ & -0.029$^{*}$ \\
 & (0.007) & (0.015) & (0.006) & (0.015) \\
\addlinespace[1em]
Number of observations & 21,925,333 & 21,925,333 & 21,925,333 & 21,925,333 \\
\midrule
\midrule
Year fixed effects & $\checkmark$ & $\checkmark$ & $\checkmark$ & $\checkmark$ \\
Controls $\times$ baseline year & $\checkmark$ & $\checkmark$ & $\checkmark$ & $\checkmark$ \\
\bottomrule
\bottomrule
\end{tabular*}
\begin{tablenotes}[flushleft]
\scriptsize
\item \textit{Notes.} The 2012--2014 panel reports the baseline exposure coefficients \(\gamma^k_{2012}\) from equation~\eqref{eq:worker_network_exposure}. For each later window, \(\delta^k_a\) measures how much the coefficient on exposure \(k\) changed relative to 2012--2014. Exposures are measured at the baseline employer. Direct exposure excludes the worker's own contribution to the wage-bill shortfall. Separation in column~2 comprises formal-sector exit and employment at another firm. Standard errors are clustered at the baseline employer and shown in parentheses. \(^{*}p<0.10\), \(^{**}p<0.05\), and \(^{***}p<0.01\).
\end{tablenotes}
\end{threeparttable}
\end{table}

%% file: tables/table_individual_wages.tex
\begin{table}[!htbp]
\centering
\caption{Two-year worker reallocation across firms by employer and network exposure}
\label{tab:table_individual_wages}
\begin{threeparttable}
\footnotesize
\setlength{\tabcolsep}{4pt}
\begin{tabular*}{\textwidth}{@{\extracolsep{\fill}}lccc@{}}
\toprule
\toprule
& Own-firm wage & Supp. wage & Buyer wage \\
& (1) & (2) & (3) \\
\midrule
\textit{Main effect: 2015--2017} &  &  &  \\
Direct exposure & 0.044$^{***}$ & 0.017$^{**}$ & 0.001 \\
 & (0.007) & (0.008) & (0.011) \\
Supplier exposure & 0.006 & 0.099$^{***}$ & 0.037$^{**}$ \\
 & (0.009) & (0.015) & (0.018) \\
Buyer exposure & 0.002 & -0.005 & 0.097$^{***}$ \\
 & (0.008) & (0.010) & (0.020) \\
\addlinespace[0.35em]
\textit{Intermediate effect: 2014--2016} &  &  &  \\
Direct exposure & 0.009 & -0.003 & 0.001 \\
 & (0.006) & (0.007) & (0.010) \\
Supplier exposure & 0.002 & 0.011 & -0.006 \\
 & (0.008) & (0.012) & (0.016) \\
Buyer exposure & 0.002 & 0.006 & 0.039$^{**}$ \\
 & (0.006) & (0.008) & (0.016) \\
\addlinespace[0.35em]
\textit{Placebo: 2013--2015} &  &  &  \\
Direct exposure & 0.014$^{***}$ & -0.004 & -0.008 \\
 & (0.005) & (0.006) & (0.008) \\
Supplier exposure & -0.001 & 0.046$^{***}$ & 0.012 \\
 & (0.007) & (0.011) & (0.015) \\
Buyer exposure & -0.008 & -0.005 & 0.053$^{***}$ \\
 & (0.006) & (0.008) & (0.018) \\
\addlinespace[0.35em]
\textit{Baseline: 2012--2014} &  &  &  \\
Direct exposure & 0.394$^{***}$ & 0.017$^{***}$ & -0.024$^{***}$ \\
 & (0.005) & (0.005) & (0.007) \\
Supplier exposure & -0.016$^{**}$ & 0.799$^{***}$ & 0.043$^{***}$ \\
 & (0.007) & (0.009) & (0.012) \\
Buyer exposure & -0.072$^{***}$ & -0.044$^{***}$ & 0.713$^{***}$ \\
 & (0.005) & (0.006) & (0.014) \\
\addlinespace[1em]
Number of observations & 15,918,963 & 15,684,908 & 15,411,579 \\
\midrule
\midrule
Year fixed effects & $\checkmark$ & $\checkmark$ & $\checkmark$ \\
Controls $\times$ baseline year & $\checkmark$ & $\checkmark$ & $\checkmark$ \\
\bottomrule
\bottomrule
\end{tabular*}
\begin{tablenotes}[flushleft]
\scriptsize
\item \textit{Notes.} The 2012--2014 panel reports the baseline exposure coefficients \(\gamma^k_{2012}\) from equation~\eqref{eq:worker_network_exposure}. For each later window, \(\delta^k_a\) measures how much the coefficient on exposure \(k\) changed relative to 2012--2014. Exposures are measured at the baseline employer. Direct exposure excludes the worker's own contribution to the wage-bill shortfall. For workers in formal employment two years later, column~1 compares log mean daily wages at the destination and original employers, both measured in the starting year. Columns~2 and~3 make the same comparison for their suppliers and buyers. Standard errors are clustered at the baseline employer and shown in parentheses. \(^{*}p<0.10\), \(^{**}p<0.05\), and \(^{***}p<0.01\).
\end{tablenotes}
\end{threeparttable}
\end{table}

%% file: tables/table_descriptive_stats.tex
\begin{table}[!htbp]
\centering
\caption{Descriptive Statistics for the Estimation Sample in 2015}
\label{tab:data_descriptive_stats}
\begingroup
\renewcommand{\arraystretch}{1.15}
\begin{tabular}{@{}lc@{}}
\toprule
\toprule
Variable & Mean \\
\midrule
Sales (1,000 TRY) & 21,208 \\
Materials (1,000 TRY) & 17,933 \\
Total workers (FTE) & 46.85 \\
Wage bill (1,000 TRY) & 1,366 \\
Exports (1,000 TRY) & 2,227 \\
Imports (1,000 TRY) & 3,784 \\
\addlinespace[0.35em]
\midrule
\addlinespace[0.25em]
Direct exposure & 0.2102 \\
Upstream exposure & 0.1416 \\
Downstream exposure & 0.1474 \\
\midrule
Observations & 132,643 \\
\bottomrule
\bottomrule
\end{tabular}
\endgroup
\end{table}

%% file: tables/main_babs_3diff_wage_npy_table.tex
\begin{table}[!htbp]
\centering
\captionsetup{justification=centering}
\caption{Three-year wage growth at firms and their trading partners}
\label{tab:main_babs_3diff_wage_npy}
\begin{threeparttable}
\footnotesize
\setlength{\tabcolsep}{4pt}
\begin{tabular*}{\textwidth}{@{\extracolsep{\fill}}lccc@{}}
\toprule
\toprule
 & Firm wage & Supplier wage, naive & Buyer wage, naive \\
 & (1) & (2) & (3) \\
\midrule
\input{tables/main_babs_3diff_wage_npy_body.tex}
\end{tabular*}
\begin{tablenotes}[flushleft]
\scriptsize
\item \textit{Notes.} In the three-year version of equation~\eqref{eq:firm_level_strategy}, the 2012--2015 panel reports the baseline exposure coefficients \(\gamma^k_{2012}\). The 2015--2018 panel reports how much each coefficient changed relative to 2012--2015 (\(\delta^k_{2015}\)). The sample includes firms observed at both ends of the window. Standard errors are in parentheses. \(^{*}p<0.10\), \(^{**}p<0.05\), and \(^{***}p<0.01\).
\end{tablenotes}
\end{threeparttable}
\end{table}

%% file: tables/main_babs_3diff_wage_npy_body.tex
\textit{Main effect: 2015--2018} &  &  &  \\
Direct exposure & 0.433$^{***}$ & -0.010 & -0.055$^{***}$ \\
 & (0.006) & (0.016) & (0.017) \\
Supplier exposure & 0.004 & 0.619$^{***}$ & -0.064$^{***}$ \\
 & (0.008) & (0.020) & (0.021) \\
Buyer exposure & -0.015$^{**}$ & -0.102$^{***}$ & 0.588$^{***}$ \\
 & (0.007) & (0.019) & (0.020) \\
\addlinespace[0.35em]
\textit{Baseline: 2012--2015} &  &  &  \\
Direct exposure & 0.110$^{***}$ & -0.286$^{***}$ & -0.274$^{***}$ \\
 & (0.004) & (0.011) & (0.011) \\
Supplier exposure & -0.101$^{***}$ & 1.416$^{***}$ & -0.025$^{*}$ \\
 & (0.005) & (0.013) & (0.013) \\
Buyer exposure & -0.074$^{***}$ & -0.094$^{***}$ & 1.216$^{***}$ \\
 & (0.004) & (0.012) & (0.012) \\
\addlinespace[1em]
Number of observations & 402,431 & 401,151 & 398,319 \\
\midrule
\midrule
Year fixed effects & $\checkmark$ & $\checkmark$ & $\checkmark$ \\
Industry $\times$ year fixed effects & $\checkmark$ & $\checkmark$ & $\checkmark$ \\
Province $\times$ year fixed effects & $\checkmark$ & $\checkmark$ & $\checkmark$ \\
\bottomrule
\bottomrule

%% file: tables/main_babs_2diff_figure2_npy_table.tex
\begin{table}[!htbp]
\centering
\captionsetup{justification=centering}
\caption{Two-year changes in firm outcomes by exposure}
\label{tab:main_babs_2diff_figure2_npy}
\begin{threeparttable}
\footnotesize
\renewcommand{\arraystretch}{0.87}
\setlength{\tabcolsep}{2pt}
\begin{tabular*}{\textwidth}{@{\extracolsep{\fill}}lccccc@{}}
\toprule
\toprule
 & \shortstack{Labor units\\(FTE)} & Wage bill & Sales & Materials & Exit \\
 & (1) & (2) & (3) & (4) & (5) \\
\midrule
\multicolumn{6}{@{}l}{\textit{Main effect: 2015--2017}} \\
Direct & -0.186$^{***}$ & 0.149$^{***}$ & -0.063$^{***}$ & -0.061$^{**}$ & 0.039$^{***}$ \\
 & (0.018) & (0.021) & (0.023) & (0.026) & (0.008) \\
Upstream & -0.059$^{***}$ & -0.079$^{***}$ & -0.155$^{***}$ & -0.167$^{***}$ & 0.047$^{***}$ \\
 & (0.022) & (0.026) & (0.029) & (0.032) & (0.009) \\
Downstream & -0.119$^{***}$ & -0.159$^{***}$ & -0.133$^{***}$ & -0.134$^{***}$ & 0.026$^{***}$ \\
 & (0.020) & (0.024) & (0.027) & (0.029) & (0.009) \\
\addlinespace[0.35em]
\multicolumn{6}{@{}l}{\textit{Intermediate effect: 2014--2016}} \\
Direct & -0.090$^{***}$ & 0.326$^{***}$ & 0.031 & -0.020 & 0.028$^{***}$ \\
 & (0.016) & (0.019) & (0.022) & (0.024) & (0.007) \\
Upstream & -0.080$^{***}$ & -0.113$^{***}$ & -0.093$^{***}$ & -0.095$^{***}$ & 0.013 \\
 & (0.020) & (0.024) & (0.027) & (0.029) & (0.009) \\
Downstream & -0.077$^{***}$ & -0.111$^{***}$ & -0.115$^{***}$ & -0.113$^{***}$ & 0.003 \\
 & (0.018) & (0.022) & (0.025) & (0.027) & (0.008) \\
\addlinespace[0.35em]
\multicolumn{6}{@{}l}{\textit{Placebo: 2013--2015}} \\
Direct & -0.020 & 0.018 & 0.009 & 0.014 & 0.003 \\
 & (0.016) & (0.019) & (0.022) & (0.024) & (0.007) \\
Upstream & -0.014 & -0.012 & -0.066$^{**}$ & -0.066$^{**}$ & 0.000 \\
 & (0.020) & (0.023) & (0.026) & (0.028) & (0.008) \\
Downstream & 0.000 & -0.011 & -0.025 & -0.031 & -0.009 \\
 & (0.018) & (0.022) & (0.024) & (0.026) & (0.008) \\
\addlinespace[0.35em]
\multicolumn{6}{@{}l}{\textit{Baseline: 2012--2014}} \\
Direct & -0.147$^{***}$ & -0.083$^{***}$ & -0.049$^{***}$ & -0.021 & 0.018$^{***}$ \\
 & (0.012) & (0.014) & (0.016) & (0.017) & (0.005) \\
Upstream & -0.081$^{***}$ & -0.158$^{***}$ & 0.047$^{***}$ & 0.106$^{***}$ & 0.072$^{***}$ \\
 & (0.014) & (0.016) & (0.018) & (0.020) & (0.006) \\
Downstream & -0.042$^{***}$ & -0.096$^{***}$ & 0.005 & -0.000 & 0.015$^{***}$ \\
 & (0.013) & (0.015) & (0.017) & (0.018) & (0.005) \\
\addlinespace[1em]
Number of observations & 447,734 & 447,734 & 447,734 & 447,734 & 447,734 \\
\midrule
\midrule
{\scriptsize Industry $\times$ year fixed effects} & $\checkmark$ & $\checkmark$ & $\checkmark$ & $\checkmark$ & $\checkmark$ \\
{\scriptsize Province $\times$ year fixed effects} & $\checkmark$ & $\checkmark$ & $\checkmark$ & $\checkmark$ & $\checkmark$ \\
\bottomrule
\bottomrule
\end{tabular*}
\begin{tablenotes}[flushleft]
\scriptsize
\item \textit{Notes.} The 2012--2014 panel reports the baseline exposure coefficients \(\gamma^k_{2012}\) from equation~\eqref{eq:firm_level_strategy}. For each later window, \(\delta^k_a\) measures how much the coefficient on exposure \(k\) changed relative to 2012--2014. Regressions are weighted by log baseline sales. Standard errors are in parentheses. \(^{*}p<0.10\), \(^{**}p<0.05\), and \(^{***}p<0.01\).
\end{tablenotes}
\end{threeparttable}
\end{table}

%% file: tables/main_babs_3diff_figure2_npy_table.tex
\begin{table}[!htbp]
\centering
\captionsetup{justification=centering}
\caption{Three-year changes in firm outcomes by exposure}
\label{tab:main_babs_3diff_figure2_npy}
\begin{threeparttable}
\footnotesize
\setlength{\tabcolsep}{2pt}
\begin{tabular*}{\textwidth}{@{\extracolsep{\fill}}lccccc@{}}
\toprule
\toprule
 & \shortstack{Labor units\\(FTE)} & Wage bill & Sales & Materials & Exit \\
 & (1) & (2) & (3) & (4) & (5) \\
\midrule
\multicolumn{6}{@{}l}{\textit{Main effect: 2015--2018}} \\
Direct & -0.199$^{***}$ & 0.111$^{***}$ & -0.181$^{***}$ & -0.163$^{***}$ & 0.070$^{***}$ \\
 & (0.021) & (0.027) & (0.030) & (0.032) & (0.011) \\
Upstream & -0.114$^{***}$ & -0.135$^{***}$ & -0.209$^{***}$ & -0.176$^{***}$ & 0.070$^{***}$ \\
 & (0.026) & (0.034) & (0.037) & (0.040) & (0.013) \\
Downstream & -0.195$^{***}$ & -0.239$^{***}$ & -0.306$^{***}$ & -0.326$^{***}$ & 0.053$^{***}$ \\
 & (0.024) & (0.031) & (0.034) & (0.037) & (0.012) \\
\addlinespace[0.35em]
\multicolumn{6}{@{}l}{\textit{Baseline: 2012--2015}} \\
Direct & -0.181$^{***}$ & -0.062$^{***}$ & -0.048$^{**}$ & -0.021 & 0.015$^{**}$ \\
 & (0.014) & (0.018) & (0.020) & (0.022) & (0.007) \\
Upstream & -0.153$^{***}$ & -0.272$^{***}$ & -0.003 & 0.057$^{**}$ & 0.137$^{***}$ \\
 & (0.017) & (0.021) & (0.023) & (0.025) & (0.008) \\
Downstream & -0.067$^{***}$ & -0.147$^{***}$ & -0.039$^{*}$ & -0.042$^{*}$ & 0.024$^{***}$ \\
 & (0.015) & (0.019) & (0.021) & (0.023) & (0.008) \\
\addlinespace[1em]
Number of observations & 439,750 & 439,750 & 439,750 & 439,750 & 439,750 \\
\midrule
\midrule
{\scriptsize Industry $\times$ year fixed effects} & $\checkmark$ & $\checkmark$ & $\checkmark$ & $\checkmark$ & $\checkmark$ \\
{\scriptsize Province $\times$ year fixed effects} & $\checkmark$ & $\checkmark$ & $\checkmark$ & $\checkmark$ & $\checkmark$ \\
\bottomrule
\bottomrule
\end{tabular*}
\begin{tablenotes}[flushleft]
\scriptsize
\item \textit{Notes.} In the three-year version of equation~\eqref{eq:firm_level_strategy}, the 2012--2015 panel reports the baseline exposure coefficients \(\gamma^k_{2012}\). The 2015--2018 panel reports how much each coefficient changed relative to 2012--2015 (\(\delta^k_{2015}\)). Regressions are weighted by log sales. Standard errors are in parentheses. \(^{*}p<0.10\), \(^{**}p<0.05\), and \(^{***}p<0.01\).
\end{tablenotes}
\end{threeparttable}
\end{table}

%% file: tables/gaponly_all.tex
\textit{Main effect: 2015--2017} &  &  &  &  &  \\
Direct exposure & 0.410$^{***}$ & -0.136$^{***}$ & -0.228$^{***}$ & -0.138$^{***}$ & 0.056$^{***}$ \\
 & (0.004) & (0.022) & (0.016) & (0.023) & (0.007) \\
\addlinespace[0.35em]
\textit{Intermediate effect: 2014--2016} &  &  &  &  &  \\
Direct exposure & 0.508$^{***}$ & -0.022 & -0.127$^{***}$ & -0.074$^{***}$ & 0.031$^{***}$ \\
 & (0.004) & (0.020) & (0.015) & (0.022) & (0.006) \\
\addlinespace[0.35em]
\textit{Placebo: 2013--2015} &  &  &  &  &  \\
Direct exposure & 0.047$^{***}$ & -0.015 & -0.021 & -0.012 & -0.001 \\
 & (0.004) & (0.020) & (0.015) & (0.022) & (0.006) \\
\addlinespace[0.35em]
\textit{Baseline: 2012-2014} &  &  &  &  &  \\
Direct exposure & 0.018$^{***}$ & -0.035$^{**}$ & -0.180$^{***}$ & 0.008 & 0.041$^{***}$ \\
 & (0.003) & (0.014) & (0.011) & (0.016) & (0.005) \\
\addlinespace[1em]
Number of observations & 428,674 & 447,734 & 447,734 & 447,734 & 447,734 \\
\midrule
\midrule
Year fixed effects & $\checkmark$ & $\checkmark$ & $\checkmark$ & $\checkmark$ & $\checkmark$ \\
Industry $\times$ year fixed effects & $\checkmark$ & $\checkmark$ & $\checkmark$ & $\checkmark$ & $\checkmark$ \\
Province $\times$ year fixed effects & $\checkmark$ & $\checkmark$ & $\checkmark$ & $\checkmark$ & $\checkmark$ \\
\bottomrule
\bottomrule

%% file: tables/gaponly_3diff_npy_table.tex
\begin{table}[!htbp]
\centering
\caption{Three-year changes in firm outcomes with direct exposure only}
\label{tab:gaponly_3diff_npy}
\small
\setlength{\tabcolsep}{4pt}
\renewcommand{\arraystretch}{0.92}
\resizebox{\textwidth}{!}{%
\begin{tabular}{lccccc}
\toprule
\toprule
& Wage & Sales & Days & Materials & Exit \\
\midrule
\input{tables/gaponly_3diff_npy_body.tex}
\end{tabular}
}

\vspace{0.45em}
\begin{minipage}{0.92\textwidth}
\footnotesize
\textit{Notes.} In the three-year version of the direct-exposure specification in Table~\ref{tab:gaponly_all}, the 2012--2015 panel reports the baseline direct exposure coefficient \(\gamma^{\mathrm{Direct}}_{2012}\). The 2015--2018 panel reports how much this coefficient changed relative to 2012--2015 (\(\delta^{\mathrm{Direct}}_{2015}\)). Wage growth is measured among surviving firms. The other columns include exiting firms. Standard errors are in parentheses. \(^{*}p<0.10\), \(^{**}p<0.05\), and \(^{***}p<0.01\).
\end{minipage}
\end{table}

%% file: tables/gaponly_3diff_npy_body.tex
\textit{Main effect: 2015--2018} &  &  &  &  &  \\
Direct exposure & 0.434$^{***}$ & -0.309$^{***}$ & -0.272$^{***}$ & -0.289$^{***}$ & 0.098$^{***}$ \\
 & (0.006) & (0.027) & (0.020) & (0.030) & (0.010) \\
\addlinespace[0.35em]
\textit{Baseline: 2012--2015} &  &  &  &  &  \\
Direct exposure & 0.064$^{***}$ & -0.059$^{***}$ & -0.240$^{***}$ & -0.017 & 0.058$^{***}$ \\
 & (0.004) & (0.018) & (0.013) & (0.020) & (0.006) \\
\addlinespace[1em]
Number of observations & 402,431 & 439,750 & 439,750 & 439,750 & 439,750 \\
\midrule
\midrule
Year fixed effects & $\checkmark$ & $\checkmark$ & $\checkmark$ & $\checkmark$ & $\checkmark$ \\
Industry $\times$ year fixed effects & $\checkmark$ & $\checkmark$ & $\checkmark$ & $\checkmark$ & $\checkmark$ \\
Province $\times$ year fixed effects & $\checkmark$ & $\checkmark$ & $\checkmark$ & $\checkmark$ & $\checkmark$ \\
\bottomrule
\bottomrule

%% file: tables/trade_intensity_2diff.tex
\begin{table}[!htbp]
\centering
\captionsetup{justification=centering}
\caption{Two-year changes in import and export intensity}
\label{tab:trade-intensity}
\begin{threeparttable}
\footnotesize
\renewcommand{\arraystretch}{0.86}
\setlength{\tabcolsep}{4pt}
\begin{tabular*}{\textwidth}{@{\extracolsep{\fill}}lcccc@{}}
\toprule
\toprule
 & \multicolumn{2}{c}{Import intensity} & \multicolumn{2}{c}{Export intensity} \\
\cmidrule(lr){2-3} \cmidrule(lr){4-5}
 & Direct & Direct + indirect & Direct & Direct + indirect \\
 & (1) & (2) & (3) & (4) \\
\midrule
\multicolumn{5}{l}{\textit{Main effect: 2015--2017}} \\
Direct & 0.001 & -0.027$^{***}$ & -0.005$^{***}$ & -0.016$^{***}$ \\
 & (0.002) & (0.004) & (0.002) & (0.003) \\
Upstream & -0.005$^{**}$ & 0.014$^{***}$ & -0.004 & -0.009$^{**}$ \\
 & (0.002) & (0.005) & (0.003) & (0.004) \\
Downstream & -0.010$^{***}$ & -0.002 & -0.006$^{**}$ & -0.015$^{***}$ \\
 & (0.002) & (0.004) & (0.003) & (0.004) \\
\addlinespace[0.35em]
\multicolumn{5}{l}{\textit{Intermediate effect: 2014--2016}} \\
Direct & 0.004$^{*}$ & -0.015$^{***}$ & 0.004$^{**}$ & -0.003 \\
 & (0.002) & (0.004) & (0.002) & (0.003) \\
Upstream & -0.003$^{*}$ & 0.026$^{***}$ & -0.003 & -0.008$^{**}$ \\
 & (0.002) & (0.004) & (0.003) & (0.004) \\
Downstream & -0.004$^{**}$ & -0.016$^{***}$ & -0.002 & 0.009$^{**}$ \\
 & (0.002) & (0.004) & (0.002) & (0.004) \\
\addlinespace[0.35em]
\multicolumn{5}{l}{\textit{Placebo: 2013--2015}} \\
Direct & -0.002 & -0.004 & 0.000 & 0.000 \\
 & (0.002) & (0.003) & (0.002) & (0.003) \\
Upstream & 0.000 & 0.006 & 0.002 & 0.003 \\
 & (0.002) & (0.004) & (0.003) & (0.004) \\
Downstream & -0.003 & -0.010$^{**}$ & 0.000 & 0.000 \\
 & (0.002) & (0.004) & (0.002) & (0.004) \\
\addlinespace[0.35em]
\multicolumn{5}{l}{\textit{Baseline: 2012--2014}} \\
Direct & -0.001 & -0.001 & -0.002$^{**}$ & -0.001 \\
 & (0.001) & (0.003) & (0.001) & (0.002) \\
Upstream & -0.002 & 0.036$^{***}$ & 0.002 & 0.001 \\
 & (0.001) & (0.003) & (0.002) & (0.003) \\
Downstream & -0.001 & -0.008$^{***}$ & -0.003 & 0.015$^{***}$ \\
 & (0.001) & (0.003) & (0.002) & (0.002) \\
\addlinespace[1em]
Number of observations & 428,674 & 428,674 & 428,674 & 428,674 \\
\midrule
\midrule
Industry $\times$ year fixed effects & $\checkmark$ & $\checkmark$ & $\checkmark$ & $\checkmark$ \\
Province $\times$ year fixed effects & $\checkmark$ & $\checkmark$ & $\checkmark$ & $\checkmark$ \\
\bottomrule
\bottomrule
\end{tabular*}
\begin{tablenotes}[flushleft]
\scriptsize
\item \textit{Notes.} The 2012--2014 panel reports the baseline exposure coefficients \(\gamma^k_{2012}\) from equation~\eqref{eq:firm_level_strategy}. For each later window, \(\delta^k_a\) measures how much the coefficient on exposure \(k\) changed relative to 2012--2014. Direct imports are divided by the sum of cost of sales and operating expenses. Direct exports are divided by sales. Columns~2 and~4 include indirect trade through up to three domestic supplier or buyer links, respectively. Regressions use surviving firms and are weighted by log baseline sales. Standard errors are in parentheses. Stars use two-sided normal tests based on standard errors rounded to three decimal places. \(^{*}p<0.10\), \(^{**}p<0.05\), and \(^{***}p<0.01\).
\end{tablenotes}
\end{threeparttable}
\end{table}

%% file: tables/partner_shares_3diff_npy_table.tex
\begin{table}[!htbp]
\centering
\captionsetup{justification=centering}
\caption{Three-year changes in firms' shares of buyers' purchases and suppliers' sales}
\label{tab:partner_shares_3diff_npy}
\begin{threeparttable}
\footnotesize
\setlength{\tabcolsep}{4pt}
\begin{tabular*}{\textwidth}{@{\extracolsep{\fill}}lcc@{}}
\toprule
\toprule
 & Share of buyers' purchases & Share of suppliers' sales \\
 & (1) & (2) \\
\midrule
\input{tables/partner_shares_3diff_npy_body.tex}
\end{tabular*}
\begin{tablenotes}[flushleft]
\scriptsize
\item \textit{Notes.} In the three-year version of equation~\eqref{eq:firm_level_strategy}, the 2012--2015 panel reports the baseline exposure coefficients \(\gamma^k_{2012}\). The 2015--2018 panel reports how much each coefficient changed relative to 2012--2015 (\(\delta^k_{2015}\)). Buyer shares are averaged using the firm's sales to each buyer, and supplier shares using its purchases from each supplier. Regressions are weighted by log sales. Standard errors are in parentheses. \(^{*}p<0.10\), \(^{**}p<0.05\), and \(^{***}p<0.01\).
\end{tablenotes}
\end{threeparttable}
\end{table}

%% file: tables/partner_shares_3diff_npy_body.tex
\textit{Main effect: 2015--2018} &  &  \\
Direct & -0.054$^{***}$ & -0.051$^{***}$ \\
 & (0.011) & (0.011) \\
Upstream & -0.057$^{***}$ & -0.125$^{***}$ \\
 & (0.014) & (0.014) \\
Downstream & -0.070$^{***}$ & -0.040$^{***}$ \\
 & (0.013) & (0.013) \\
\addlinespace[0.35em]
\textit{Baseline: 2012--2015} &  &  \\
Direct & 0.001 & 0.000 \\
 & (0.008) & (0.007) \\
Upstream & -0.122$^{***}$ & -0.213$^{***}$ \\
 & (0.009) & (0.009) \\
Downstream & -0.078$^{***}$ & -0.011 \\
 & (0.008) & (0.008) \\
\addlinespace[1em]
Number of observations & 439,750 & 439,750 \\
\midrule
\midrule
Industry $\times$ year fixed effects & $\checkmark$ & $\checkmark$ \\
Province $\times$ year fixed effects & $\checkmark$ & $\checkmark$ \\
\bottomrule
\bottomrule

%% file: tables/bins_wages.tex
\textit{Main effect: 2015--2017} &  &  &  &  &  &  &  &  &  \\
Direct exposure & 0.446$^{***}$ & 0.424$^{***}$ & 0.334$^{***}$ & 0.030 & -0.006 & -0.082$^{*}$ & -0.032 & -0.001 & -0.030 \\
 & (0.007) & (0.007) & (0.017) & (0.020) & (0.020) & (0.045) & (0.022) & (0.021) & (0.048) \\
Supplier exposure & -0.010 & -0.007 & 0.038$^{*}$ & 0.614$^{***}$ & 0.499$^{***}$ & 0.386$^{***}$ & -0.013 & -0.135$^{***}$ & -0.222$^{***}$ \\
 & (0.008) & (0.009) & (0.023) & (0.021) & (0.026) & (0.064) & (0.022) & (0.028) & (0.068) \\
Buyer exposure & -0.001 & -0.027$^{***}$ & -0.093$^{***}$ & -0.111$^{***}$ & -0.097$^{***}$ & -0.047 & 0.543$^{***}$ & 0.473$^{***}$ & 0.470$^{***}$ \\
 & (0.007) & (0.008) & (0.019) & (0.020) & (0.023) & (0.052) & (0.021) & (0.024) & (0.055) \\
\addlinespace[0.35em]
\textit{Intermediate effect: 2014--2016} &  &  &  &  &  &  &  &  &  \\
Direct exposure & 0.554$^{***}$ & 0.509$^{***}$ & 0.414$^{***}$ & 0.037$^{*}$ & 0.030$^{*}$ & -0.027 & 0.010 & 0.038$^{*}$ & -0.019 \\
 & (0.007) & (0.007) & (0.015) & (0.019) & (0.018) & (0.041) & (0.020) & (0.020) & (0.044) \\
Supplier exposure & -0.003 & 0.001 & 0.049$^{**}$ & 0.516$^{***}$ & 0.439$^{***}$ & 0.480$^{***}$ & 0.015 & -0.031 & -0.114$^{*}$ \\
 & (0.007) & (0.009) & (0.021) & (0.019) & (0.023) & (0.058) & (0.021) & (0.025) & (0.062) \\
Buyer exposure & 0.004 & -0.012 & -0.084$^{***}$ & -0.045$^{**}$ & -0.028 & -0.053 & 0.509$^{***}$ & 0.403$^{***}$ & 0.390$^{***}$ \\
 & (0.007) & (0.008) & (0.017) & (0.018) & (0.021) & (0.047) & (0.019) & (0.022) & (0.051) \\
\addlinespace[0.35em]
\textit{Placebo: 2013--2015} &  &  &  &  &  &  &  &  &  \\
Direct exposure & 0.083$^{***}$ & 0.046$^{***}$ & -0.010 & 0.053$^{***}$ & 0.010 & 0.012 & -0.013 & 0.034$^{*}$ & -0.009 \\
 & (0.007) & (0.007) & (0.015) & (0.019) & (0.018) & (0.040) & (0.020) & (0.019) & (0.043) \\
Supplier exposure & 0.007 & -0.004 & 0.022 & 0.056$^{***}$ & 0.063$^{***}$ & 0.122$^{**}$ & 0.006 & -0.024 & -0.085 \\
 & (0.007) & (0.008) & (0.021) & (0.019) & (0.023) & (0.057) & (0.020) & (0.024) & (0.061) \\
Buyer exposure & -0.009 & -0.010 & -0.012 & -0.013 & 0.002 & -0.004 & 0.071$^{***}$ & 0.021 & 0.012 \\
 & (0.007) & (0.007) & (0.017) & (0.018) & (0.020) & (0.046) & (0.019) & (0.022) & (0.050) \\
\addlinespace[0.35em]
\textit{Baseline: 2012--2014} &  &  &  &  &  &  &  &  &  \\
Direct exposure & 0.023$^{***}$ & 0.061$^{***}$ & 0.207$^{***}$ & -0.255$^{***}$ & 0.034$^{*}$ & 0.099$^{***}$ & -0.223$^{***}$ & 0.002 & 0.022 \\
 & (0.005) & (0.007) & (0.011) & (0.014) & (0.019) & (0.031) & (0.015) & (0.020) & (0.033) \\
Supplier exposure & -0.048$^{***}$ & -0.025$^{***}$ & -0.030$^{*}$ & 1.075$^{***}$ & -0.044$^{**}$ & -0.120$^{***}$ & -0.065$^{***}$ & 0.091$^{***}$ & 0.160$^{***}$ \\
 & (0.005) & (0.007) & (0.015) & (0.013) & (0.020) & (0.042) & (0.014) & (0.022) & (0.045) \\
Buyer exposure & -0.055$^{***}$ & 0.008 & 0.095$^{***}$ & -0.111$^{***}$ & 0.051$^{***}$ & 0.079$^{**}$ & 0.924$^{***}$ & -0.015 & 0.060 \\
 & (0.005) & (0.007) & (0.013) & (0.012) & (0.018) & (0.034) & (0.013) & (0.019) & (0.037) \\
\addlinespace[1em]
Number of observations & 428,674 & 428,674 & 428,674 & 427,225 & 427,225 & 427,225 & 423,908 & 423,908 & 423,908 \\
\midrule
\midrule
Employment-bin $\times$ year fixed effects & $\checkmark$ & $\checkmark$ & $\checkmark$ & $\checkmark$ & $\checkmark$ & $\checkmark$ & $\checkmark$ & $\checkmark$ & $\checkmark$ \\
Industry $\times$ year fixed effects & $\checkmark$ & $\checkmark$ & $\checkmark$ & $\checkmark$ & $\checkmark$ & $\checkmark$ & $\checkmark$ & $\checkmark$ & $\checkmark$ \\
Province $\times$ year fixed effects & $\checkmark$ & $\checkmark$ & $\checkmark$ & $\checkmark$ & $\checkmark$ & $\checkmark$ & $\checkmark$ & $\checkmark$ & $\checkmark$ \\
\bottomrule
\bottomrule

%% file: tables/bins_ext.tex
\textit{Main effect: 2015--2017} &  &  &  &  &  &  &  &  &  &  &  &  \\
Direct exposure & -0.062$^{*}$ & -0.034 & -0.107 & -0.140$^{***}$ & -0.198$^{***}$ & -0.180$^{***}$ & -0.036 & -0.050 & -0.153$^{*}$ & 0.020 & 0.045$^{***}$ & 0.023 \\
 & (0.037) & (0.037) & (0.083) & (0.028) & (0.027) & (0.061) & (0.041) & (0.040) & (0.090) & (0.012) & (0.012) & (0.027) \\
Supplier exposure & -0.098$^{**}$ & -0.230$^{***}$ & -0.054 & -0.026 & -0.078$^{**}$ & -0.184$^{**}$ & -0.107$^{***}$ & -0.253$^{***}$ & 0.019 & 0.036$^{***}$ & 0.056$^{***}$ & 0.067$^{*}$ \\
 & (0.038) & (0.047) & (0.116) & (0.028) & (0.035) & (0.086) & (0.041) & (0.051) & (0.127) & (0.012) & (0.015) & (0.037) \\
Buyer exposure & -0.172$^{***}$ & -0.079$^{*}$ & -0.090 & -0.128$^{***}$ & -0.091$^{***}$ & -0.186$^{***}$ & -0.196$^{***}$ & -0.070 & -0.015 & 0.037$^{***}$ & 0.009 & 0.022 \\
 & (0.036) & (0.042) & (0.095) & (0.026) & (0.031) & (0.070) & (0.039) & (0.045) & (0.104) & (0.012) & (0.013) & (0.031) \\
\addlinespace[0.35em]
\textit{Intermediate effect: 2014--2016} &  &  &  &  &  &  &  &  &  &  &  &  \\
Direct exposure & 0.049 & 0.013 & 0.091 & -0.040 & -0.113$^{***}$ & -0.072 & 0.031 & -0.063$^{*}$ & 0.029 & 0.012 & 0.044$^{***}$ & -0.022 \\
 & (0.035) & (0.034) & (0.075) & (0.026) & (0.025) & (0.055) & (0.038) & (0.037) & (0.082) & (0.011) & (0.011) & (0.024) \\
Supplier exposure & -0.082$^{**}$ & -0.104$^{**}$ & -0.021 & -0.076$^{***}$ & -0.062$^{**}$ & -0.172$^{**}$ & -0.083$^{**}$ & -0.120$^{***}$ & 0.054 & 0.012 & 0.013 & -0.008 \\
 & (0.035) & (0.043) & (0.106) & (0.026) & (0.032) & (0.078) & (0.038) & (0.047) & (0.116) & (0.011) & (0.014) & (0.034) \\
Buyer exposure & -0.088$^{***}$ & -0.138$^{***}$ & -0.172$^{**}$ & -0.068$^{***}$ & -0.080$^{***}$ & -0.136$^{**}$ & -0.092$^{**}$ & -0.128$^{***}$ & -0.154 & -0.008 & 0.004 & 0.064$^{**}$ \\
 & (0.033) & (0.038) & (0.087) & (0.024) & (0.028) & (0.064) & (0.036) & (0.041) & (0.094) & (0.011) & (0.012) & (0.028) \\
\addlinespace[0.35em]
\textit{Placebo: 2013--2015} &  &  &  &  &  &  &  &  &  &  &  &  \\
Direct exposure & 0.028 & 0.004 & 0.002 & 0.048$^{*}$ & -0.040 & -0.114$^{**}$ & 0.043 & -0.006 & 0.058 & -0.008 & 0.010 & -0.027 \\
 & (0.035) & (0.033) & (0.074) & (0.026) & (0.025) & (0.054) & (0.038) & (0.037) & (0.080) & (0.011) & (0.011) & (0.024) \\
Supplier exposure & -0.029 & -0.101$^{**}$ & -0.160 & 0.003 & -0.027 & -0.095 & -0.026 & -0.095$^{**}$ & -0.200$^{*}$ & -0.007 & 0.014 & -0.003 \\
 & (0.034) & (0.042) & (0.104) & (0.025) & (0.031) & (0.077) & (0.038) & (0.046) & (0.113) & (0.011) & (0.014) & (0.033) \\
Buyer exposure & -0.054$^{*}$ & -0.023 & 0.139 & -0.015 & 0.009 & 0.042 & -0.063$^{*}$ & -0.027 & 0.140 & -0.017$^{*}$ & -0.004 & -0.001 \\
 & (0.032) & (0.037) & (0.085) & (0.024) & (0.028) & (0.063) & (0.035) & (0.041) & (0.093) & (0.010) & (0.012) & (0.027) \\
\addlinespace[0.35em]
\textit{Baseline: 2012--2014} &  &  &  &  &  &  &  &  &  &  &  &  \\
Direct exposure & -0.165$^{***}$ & 0.142$^{***}$ & 0.207$^{***}$ & -0.288$^{***}$ & 0.187$^{***}$ & 0.255$^{***}$ & -0.145$^{***}$ & 0.151$^{***}$ & 0.197$^{***}$ & 0.036$^{***}$ & -0.047$^{***}$ & -0.036$^{**}$ \\
 & (0.026) & (0.034) & (0.057) & (0.019) & (0.025) & (0.042) & (0.028) & (0.037) & (0.063) & (0.008) & (0.011) & (0.018) \\
Supplier exposure & 0.034 & 0.033 & -0.066 & -0.088$^{***}$ & 0.023 & -0.055 & 0.077$^{***}$ & 0.055 & 0.061 & 0.089$^{***}$ & -0.042$^{***}$ & -0.085$^{***}$ \\
 & (0.024) & (0.037) & (0.077) & (0.018) & (0.027) & (0.057) & (0.026) & (0.040) & (0.084) & (0.008) & (0.012) & (0.025) \\
Buyer exposure & 0.044$^{**}$ & -0.065$^{*}$ & -0.147$^{**}$ & -0.043$^{***}$ & -0.007 & 0.051 & 0.065$^{***}$ & -0.104$^{***}$ & -0.308$^{***}$ & 0.026$^{***}$ & -0.036$^{***}$ & -0.019 \\
 & (0.023) & (0.033) & (0.063) & (0.017) & (0.024) & (0.047) & (0.025) & (0.036) & (0.069) & (0.007) & (0.011) & (0.020) \\
\addlinespace[1em]
Number of observations & 447,734 & 447,734 & 447,734 & 447,734 & 447,734 & 447,734 & 447,734 & 447,734 & 447,734 & 447,734 & 447,734 & 447,734 \\
\midrule
\midrule
Employment-bin $\times$ year fixed effects & $\checkmark$ & $\checkmark$ & $\checkmark$ & $\checkmark$ & $\checkmark$ & $\checkmark$ & $\checkmark$ & $\checkmark$ & $\checkmark$ & $\checkmark$ & $\checkmark$ & $\checkmark$ \\
Industry $\times$ year fixed effects & $\checkmark$ & $\checkmark$ & $\checkmark$ & $\checkmark$ & $\checkmark$ & $\checkmark$ & $\checkmark$ & $\checkmark$ & $\checkmark$ & $\checkmark$ & $\checkmark$ & $\checkmark$ \\
Province $\times$ year fixed effects & $\checkmark$ & $\checkmark$ & $\checkmark$ & $\checkmark$ & $\checkmark$ & $\checkmark$ & $\checkmark$ & $\checkmark$ & $\checkmark$ & $\checkmark$ & $\checkmark$ & $\checkmark$ \\
\bottomrule
\bottomrule

%% file: tables/industry_subgroups.tex
\begingroup
\footnotesize
\setlength{\tabcolsep}{0pt}
\setlength{\LTleft}{-0.10\linewidth plus 1fill}
\setlength{\LTright}{-0.10\linewidth plus 1fill}
\setlength{\LTcapwidth}{\textwidth}
\newcommand{\industrycolumns}{\textbf{NACE code} & \textbf{Economic activity} \\}
\newcommand{\industrysection}[1]{\multicolumn{2}{@{}p{1.20\linewidth}@{}}{\itshape #1} \\*[0.2em]}
\newcommand{\industrygroup}[1]{\addlinespace[0.5em]\multicolumn{2}{@{}p{1.20\linewidth}@{}}{\raggedright\bfseries #1} \\*[0.15em]}
\newcommand{\industrynote}[1]{\multicolumn{2}{@{}p{1.20\linewidth}@{}}{\raggedright #1} \\*}
\begin{longtable}{@{}p{0.16\linewidth}@{\hspace{0.035\linewidth}}>{\raggedright\arraybackslash}p{1.005\linewidth}@{}}
\caption{Industry subgroup definitions}\label{tab:industry-subgroups}\\
\toprule\toprule
\industrycolumns
\midrule
\endfirsthead
\caption[]{Industry subgroup definitions \textit{(continued)}}\\
\toprule\toprule
\industrycolumns
\midrule
\endhead
\endfoot
\endlastfoot
\industrynote{\textit{Notes.} Industry names follow NACE Rev.~2.1 for manufacturing goods and NACE Rev.~2 for services \citep{eurostatnace}. Some activity names are abbreviated for readability.}
\addlinespace[0.5em]
\industrysection{Panel A. Manufacturing by type of goods}
\industrynote{Two-digit codes cover whole eligible divisions. Three-digit codes identify individual activities within a division. N.e.c. means not elsewhere classified.}
\industrygroup{Capital goods}
28 & Machinery and equipment n.e.c. \\
29 & Motor vehicles, trailers and semi-trailers \\
33 & Repair, maintenance and installation of machinery and equipment \\
25.1 & Structural metal products \\
25.2 & Tanks, reservoirs and containers of metal \\
25.3 & Weapons and ammunition \\
26.2 & Computers and peripheral equipment \\
26.3 & Communication equipment \\
26.5 & Measuring and testing instruments, clocks and watches \\
26.6 & Irradiation, electromedical and electrotherapeutic equipment \\
30.1 & Building of ships and boats \\
30.2 & Railway locomotives and rolling stock \\
30.3 & Aircraft, spacecraft and related machinery \\
30.4 & Military fighting vehicles \\
32.5 & Medical and dental instruments and supplies \\
\industrygroup{Intermediate goods}
16 & Wood and cork products (except furniture), and articles of straw and plaiting materials \\
17 & Paper and paper products \\
22 & Rubber and plastic products \\
23 & Other non-metallic mineral products \\
24 & Basic metals \\
10.6 & Grain mill products, starches and starch products \\
10.9 & Prepared animal feeds \\
13.1 & Preparation and spinning of textile fibres \\
13.2 & Weaving of textiles \\
13.3 & Finishing of textiles \\
20.1 & Basic chemicals, fertilisers and nitrogen compounds, plastics and synthetic rubber in primary forms \\
20.2 & Pesticides, disinfectants and other agrochemical products \\
20.3 & Paints, varnishes and similar coatings, printing ink and mastics \\
20.5 & Other chemical products \\
20.6 & Man-made fibres \\
\bottomrule\bottomrule
\newpage
\industrysection{Panel A. Manufacturing by type of goods (continued)}
\industrygroup{Intermediate goods (continued)}
25.4 & Forging and shaping metal and powder metallurgy \\
25.5 & Treatment and coating of metals, and machining \\
25.6 & Cutlery, tools and general hardware \\
25.9 & Other fabricated metal products \\
26.1 & Electronic components and boards \\
27.1 & Electric motors, generators, transformers, and electricity distribution and control apparatus \\
27.2 & Batteries and accumulators \\
27.3 & Wiring and wiring devices \\
27.4 & Lighting equipment \\
27.9 & Other electrical equipment \\
\industrygroup{Consumer non-durables}
11 & Beverages \\
14 & Wearing apparel \\
15 & Leather and related products of other materials \\
18 & Printing and reproduction of recorded media \\
10.1 & Processing and preserving of meat and production of meat products \\
10.2 & Processing and preserving of fish, crustaceans and molluscs \\
10.3 & Processing and preserving of fruit and vegetables \\
10.4 & Vegetable and animal oils and fats \\
10.5 & Dairy products and edible ice \\
10.7 & Bakery and farinaceous products \\
10.8 & Other food products \\
13.9 & Other textiles \\
20.4 & Washing, cleaning and polishing preparations \\
32.3 & Sports goods \\
32.4 & Games and toys \\
32.9 & Manufacturing n.e.c. \\
\industrygroup{Consumer durables}
31 & Furniture \\
26.4 & Consumer electronics \\
26.7 & Optical instruments, magnetic and optical media and photographic equipment \\
27.5 & Domestic appliances \\
30.9 & Transport equipment n.e.c. \\
32.1 & Jewellery, bijouterie and related articles \\
32.2 & Musical instruments \\
\bottomrule\bottomrule
\newpage
\industrysection{Panel B. Services by knowledge intensity}
\industrynote{Service divisions are grouped using \href{https://ec.europa.eu/eurostat/cache/metadata/Annexes/htec_esms_an_8.pdf}{Eurostat's Knowledge Intensive Activities (KIA) classification}. The sample excludes wholesale classes 46.35, 46.46 and 46.71 and retail classes 47.26, 47.30 and 47.73.}
\industrygroup{Service divisions classified as knowledge-intensive activities}
51 & Air transport \\
58 & Publishing activities \\
59 & Motion picture, video and television programme production, sound recording and music publishing activities \\
60 & Programming and broadcasting activities \\
61 & Telecommunications \\
62 & Computer programming, consultancy and related activities \\
63 & Information service activities \\
69 & Legal and accounting activities \\
70 & Activities of head offices; management consultancy activities \\
71 & Architectural and engineering activities; technical testing and analysis \\
72 & Scientific research and development \\
73 & Advertising and market research \\
74 & Other professional, scientific and technical activities \\
75 & Veterinary activities \\
78 & Employment activities \\
79 & Travel agency, tour operator reservation service and related activities \\
\industrygroup{Remaining services}
45 & Wholesale and retail trade and repair of motor vehicles and motorcycles \\
46 & Wholesale trade, except of motor vehicles and motorcycles \\
47 & Retail trade, except of motor vehicles and motorcycles \\
49 & Land transport and transport via pipelines \\
50 & Water transport \\
52 & Warehousing and support activities for transportation \\
53 & Postal and courier activities \\
55 & Accommodation \\
56 & Food and beverage service activities \\
68 & Real estate activities \\
77 & Rental and leasing activities \\
80 & Security and investigation activities \\
81 & Services to buildings and landscape activities \\
82 & Office administrative, office support and other business support activities \\
\bottomrule\bottomrule
\end{longtable}
\endgroup

%% file: tables/table_individual_wage_bins_3year.tex
\begin{table}[!htbp]
\centering
\caption{Three-year wage and employment outcomes by starting-wage bin}
\label{tab:worker_wage_bins_3year}
\begin{threeparttable}
\begingroup
\scriptsize
\setlength{\tabcolsep}{4pt}
\renewcommand{\arraystretch}{0.92}
\begin{tabular*}{\linewidth}{@{\extracolsep{\fill}}lccc@{}}
\toprule
\toprule
& Wage & Days & Exit \\
& (1) & (2) & (3) \\
\midrule
\multicolumn{4}{l}{\textit{Panel A: Wage bin 1}} \\
2012--2015 (Baseline) & 0.136$^{***}$ & -1.084$^{***}$ & 1.071$^{***}$ \\
 & $(0.009)$ & $(0.009)$ & $(0.008)$ \\
2015--2018 (Main effect) & 0.081$^{***}$ & -0.050$^{***}$ & 0.050$^{***}$ \\
 & $(0.001)$ & $(0.002)$ & $(0.002)$ \\
\addlinespace[0.12em]
\multicolumn{4}{l}{\textit{Panel B: Wage bin 2}} \\
2012--2015 (Baseline) & 0.016$^{*}$ & -1.029$^{***}$ & 1.020$^{***}$ \\
 & $(0.009)$ & $(0.010)$ & $(0.008)$ \\
2015--2018 (Main effect) & 0.037$^{***}$ & -0.027$^{***}$ & 0.027$^{***}$ \\
 & $(0.005)$ & $(0.002)$ & $(0.002)$ \\
\addlinespace[0.12em]
\multicolumn{4}{l}{\textit{Panel C: Wage bin 3}} \\
2012--2015 (Baseline) & -0.055$^{***}$ & -1.018$^{***}$ & 1.009$^{***}$ \\
 & $(0.013)$ & $(0.010)$ & $(0.008)$ \\
2015--2018 (Main effect) & -0.007 & -0.007$^{*}$ & 0.007$^{**}$ \\
 & $(0.011)$ & $(0.004)$ & $(0.003)$ \\
\addlinespace[0.12em]
\multicolumn{4}{l}{\textit{Panel D: Wage bin 4}} \\
2012--2015 (Baseline) & -0.067$^{***}$ & -1.017$^{***}$ & 1.010$^{***}$ \\
 & $(0.011)$ & $(0.010)$ & $(0.009)$ \\
2015--2018 (Main effect) & -0.016 & 0.000 & 0.001 \\
 & $(0.010)$ & $(0.004)$ & $(0.003)$ \\
\midrule
Number of observations & 15,703,456 & 20,649,707 & 20,649,707 \\
\bottomrule
\bottomrule
\end{tabular*}
\endgroup

\begin{tablenotes}[flushleft]
\scriptsize
\item \textit{Notes.} Within each wage bin \(k\), the 2012--2015 row reports the baseline coefficient \(\gamma_{2012}^{(k)}\) from the three-year version of equation~\eqref{eq:worker_wage_bins}. The 2015--2018 row reports how much the outcome changed for workers in that bin relative to 2012--2015 (\(\delta_{2015}^{(k)}\)). The wage column includes workers with an observed wage at both dates. Standard errors are clustered at the baseline employer and shown in parentheses. \(^{*}p<0.10\), \(^{**}p<0.05\), and \(^{***}p<0.01\).
\end{tablenotes}
\end{threeparttable}
\end{table}

%% file: tables/table_individual_labor_3year.tex
\begin{table}[!htbp]
\centering
\caption{Three-year worker employment outcomes by employer and network exposure}
\label{tab:worker_labor_3year}
\begin{threeparttable}
\footnotesize
\setlength{\tabcolsep}{2pt}
\renewcommand{\arraystretch}{0.93}
\begin{tabular*}{\textwidth}{@{\extracolsep{\fill}}lcccc@{}}
\toprule
\toprule
 & & & \multicolumn{2}{c}{Components of separation} \\
\cmidrule(lr){4-5}
 & \shortstack{Growth in\\days worked} & \shortstack{Separation from\\baseline employer} & \shortstack{Formal-sector\\exit} & \shortstack{Employment at\\another firm} \\
& (1) & (2) & (3) & (4) \\
\midrule
\multicolumn{5}{@{}l}{\textit{Main effect: 2015--2018}} \\
Direct exposure & -0.017 & -0.030 & 0.007 & -0.037$^{**}$ \\
                  & (0.013) & (0.019) & (0.012) & (0.018) \\
Supplier exposure & -0.130$^{***}$ & 0.170$^{***}$ & 0.131$^{***}$ & 0.040 \\
                  & (0.025) & (0.025) & (0.025) & (0.025) \\
Buyer exposure & -0.033$^{*}$ & 0.070$^{***}$ & 0.032$^{*}$ & 0.038 \\
                  & (0.018) & (0.022) & (0.018) & (0.028) \\
\addlinespace[0.35em]
\multicolumn{5}{@{}l}{\textit{Baseline: 2012--2015}} \\
Direct exposure & -0.048$^{***}$ & -0.026$^{*}$ & 0.039$^{***}$ & -0.065$^{***}$ \\
                  & (0.006) & (0.014) & (0.005) & (0.013) \\
Supplier exposure & -0.125$^{***}$ & 0.267$^{***}$ & 0.120$^{***}$ & 0.148$^{***}$ \\
                  & (0.008) & (0.018) & (0.008) & (0.016) \\
Buyer exposure & -0.037$^{***}$ & -0.010 & 0.037$^{***}$ & -0.048$^{***}$ \\
                  & (0.008) & (0.016) & (0.007) & (0.016) \\
\addlinespace[1em]
Number of observations & 20,649,707 & 20,649,707 & 20,649,707 & 20,649,707 \\
\midrule
\midrule
Year fixed effects & $\checkmark$ & $\checkmark$ & $\checkmark$ & $\checkmark$ \\
Controls $\times$ baseline year & $\checkmark$ & $\checkmark$ & $\checkmark$ & $\checkmark$ \\
\bottomrule
\bottomrule
\end{tabular*}
\begin{tablenotes}[flushleft]
\scriptsize
\item \textit{Notes.} In the three-year version of equation~\eqref{eq:worker_network_exposure}, the 2012--2015 panel reports the baseline exposure coefficients \(\gamma^k_{2012}\). The 2015--2018 panel reports how much each coefficient changed relative to 2012--2015 (\(\delta^k_{2015}\)). Exposures are measured at the baseline employer. Direct exposure excludes the worker's own contribution to the wage-bill shortfall. Separation in column~2 comprises formal-sector exit and employment at another firm. Standard errors are clustered at the baseline employer and shown in parentheses. \(^{*}p<0.10\), \(^{**}p<0.05\), and \(^{***}p<0.01\).
\end{tablenotes}
\end{threeparttable}
\end{table}

%% file: tables/table_individual_wages_3year.tex
\begin{table}[!htbp]
\centering
\caption{Three-year worker reallocation across firms by employer and network exposure}
\label{tab:worker_wages_3year}
\begin{threeparttable}
\footnotesize
\setlength{\tabcolsep}{4pt}
\begin{tabular*}{\textwidth}{@{\extracolsep{\fill}}lccc@{}}
\toprule
\toprule
& Own-firm wage & Supp. wage & Buyer wage \\
& (1) & (2) & (3) \\
\midrule
\textit{Main effect: 2015--2018} &  &  &  \\
Direct exposure & 0.043$^{***}$ & -0.007 & 0.018 \\
                  & (0.008) & (0.009) & (0.013) \\
Supplier exposure & 0.052$^{***}$ & 0.163$^{***}$ & 0.027 \\
                  & (0.013) & (0.017) & (0.019) \\
Buyer exposure & 0.008 & 0.012 & 0.099$^{***}$ \\
                  & (0.009) & (0.010) & (0.024) \\
\addlinespace[0.35em]
\textit{Baseline: 2012--2015} &  &  &  \\
Direct exposure & 0.522$^{***}$ & 0.011$^{*}$ & -0.039$^{***}$ \\
                  & (0.006) & (0.006) & (0.009) \\
Supplier exposure & -0.026$^{***}$ & 1.041$^{***}$ & 0.071$^{***}$ \\
                  & (0.009) & (0.012) & (0.014) \\
Buyer exposure & -0.109$^{***}$ & -0.060$^{***}$ & 0.913$^{***}$ \\
                  & (0.006) & (0.008) & (0.016) \\
\addlinespace[1em]
Number of observations & 13,651,141 & 13,461,650 & 13,219,466 \\
\midrule
\midrule
Year fixed effects & $\checkmark$ & $\checkmark$ & $\checkmark$ \\
Controls $\times$ baseline year & $\checkmark$ & $\checkmark$ & $\checkmark$ \\
\bottomrule
\bottomrule
\end{tabular*}
\begin{tablenotes}[flushleft]
\scriptsize
\item \textit{Notes.} In the three-year version of equation~\eqref{eq:worker_network_exposure}, the 2012--2015 panel reports the baseline exposure coefficients \(\gamma^k_{2012}\). The 2015--2018 panel reports how much each coefficient changed relative to 2012--2015 (\(\delta^k_{2015}\)). Exposures are measured at the baseline employer. Direct exposure excludes the worker's own contribution to the wage-bill shortfall. For workers in formal employment three years later, column~1 compares log mean daily wages at the destination and original employers, both measured in the starting year. Columns~2 and~3 make the same comparison for their suppliers and buyers. Standard errors are clustered at the baseline employer and shown in parentheses. \(^{*}p<0.10\), \(^{**}p<0.05\), and \(^{***}p<0.01\).
\end{tablenotes}
\end{threeparttable}
\end{table}